\documentclass[10pt,journal,letterpaper]{IEEEtran}
\usepackage[caption=false,font=footnotesize]{subfig}
\usepackage[table,dvipsnames]{xcolor}
\usepackage{cite}
\usepackage{amsmath,amssymb,amsfonts}
\usepackage{graphicx}
\usepackage{epstopdf}
\usepackage{textcomp}
\usepackage{float}
\usepackage{multirow}

\usepackage{amsthm}
\usepackage[hidelinks]{hyperref}
\usepackage{bm}
\usepackage{booktabs}
\usepackage{mathtools}
\mathtoolsset{showonlyrefs}
\usepackage{tikz}
\usepackage{tikz-3dplot}
\usepackage{tabularx}
\usepackage{array}
\usepackage{ragged2e}
\usepackage{amsmath,amssymb,booktabs,tabularx,array,ragged2e}
\usepackage[T1]{fontenc}
\usepackage{amsmath,amssymb,graphicx,booktabs,array,tabularx}
\usepackage{mathptmx,microtype,tikz,capt-of}
\usepackage[hidelinks]{hyperref}
\usetikzlibrary{arrows.meta,calc}
\definecolor{ProposedShade}{RGB}{230,245,236}
\newcolumntype{Y}{>{\RaggedRight\arraybackslash}X}
\newcolumntype{Z}{>{\columncolor{ProposedShade}\RaggedRight\arraybackslash}X}

\def\BibTeX{{\rm B\kern-.05em{\sc i\kern-.025em b}\kern-.08em
    T\kern-.1667em\lower.7ex\hbox{E}\kern-.125emX}}

\newtheorem*{definition2*}{Problem Definition}

\newtheorem{lemma}{Lemma}
\newtheorem*{corollary*}{Corollary}
\newtheorem{prop}{Proposition}
\newtheorem{theorem}{Theorem}

\newcommand{\SO}{\mathrm{SO}}
\newcommand{\SE}{\mathrm{SE}}
\newcommand{\R}{\mathbb{R}}
\newcommand{\Id}{\mathbf I}
\newcommand{\rank}{\operatorname{rank}}
\newcommand{\tr}{\operatorname{tr}}

\newcommand{\Ad}{\operatorname{Ad}}
\newcommand{\ad}{\operatorname{ad}}
\newcommand{\Skew}{\operatorname{skew}}
\newcommand{\Sym}{\operatorname{sym}}
\newcommand{\Log}{\operatorname{Log}}
\newcommand{\grad}{\operatorname{grad}}
\newcommand{\dist}{\operatorname{dist}}

\allowdisplaybreaks

\ifdefined\pdfinfoomitdate\pdfinfoomitdate=1\fi

\newcommand{\afcom}[1]{} %
\newcommand{\afmod}[1]{#1}

\title{\color{black} Geometric Adaptive Control of Fully Actuated Multirotors with Uncertain Rotor Configurations and Aerodynamics}

\newif\ifanonymous
\anonymousfalse
\author{Ahmed Ali$^{*}$, Ayham Alharbat$^{*,\dagger}$, Chiara Gabellieri$^{*}$, Antonio Franchi$^{*,\ddagger}$%
\thanks{$^*$ Robotics and Mechatronics Department, Electrical Engineering, Mathematics, and Computer Science (EEMCS) Faculty, University of Twente, 7500 AE Enschede, The Netherlands. {\footnotesize ahmed.ali@utwente.nl, schol@r-alharbat.com, c.gabellieri@utwente.nl, schol@r-franchi.eu}}%
\thanks{$^\dagger$ Smart Mechatronics and Robotics Research Group, Saxion University of Applied Science, 7513 AB Enschede, The Netherlands. {\footnotesize schol@r-alharbat.com}}%
\thanks{$^\ddagger$ Department of Computer, Control and Management Engineering, Sapienza University of Rome, 00185 Rome, Italy. {\footnotesize schol@r-franchi.eu}}%
\thanks{This work was partially funded by the Horizon Europe research agreement no. 101120732 (AUTOASSESS) and NWO OTP AVIATOR.}}
\IEEEoverridecommandlockouts 

\begin{document}

\maketitle
\pagestyle{empty}
\thispagestyle{empty}
\begin{abstract}

 \textcolor{black}{This work presents a geometric adaptive control framework that updates the allocation map of fully actuated multirotors online by evolving rotor parameters intrinsically on their natural manifold. Each propeller is described by its thrust direction on the unit sphere, its moment arm in the corresponding tangent space, and its positive thrust and drag coefficients, ensuring that the adapted parameters always define a physically admissible allocation map. The update law uses a product Riemannian metric combining the Sasaki metric on \(T\mathbb S^2\) with metrics on the positive aerodynamic coefficients and requires only four physically interpretable adaptation gains. A barrier-based Riemannian projection keeps the singular values of the estimated map within prescribed bounds, preserving surjectivity throughout adaptation. Under mild assumptions, Lyapunov analysis establishes local uniform exponential stability of the desired pose for constant allocation maps. For time-varying allocation maps and reference motion, the tracking errors converge uniformly exponentially to a bounded-error tube whose radius depends on their rates of variation. Experiments covering different controller tunings, maneuvers, and large randomized rotor-parameter perturbations show reductions of up to \(86.0\%\) and \(92.0\%\) in position and attitude RMS tracking errors, respectively, relative to a fixed-allocation geometric controller with integral action.}
\end{abstract}
\section{introduction}
\subsection{Motivation}
Over the past decade, the application scope of aerial vehicles has considerably expanded, encompassing increasingly demanding tasks and operating conditions. This evolution has introduced new challenges in task execution precision, robustness, agility, and physical interaction, motivating the development of many sophisticated control strategies whose success relies heavily on the subtle assumption that the controller model incorporates an allocation map which is an accurate \textcolor{black}{and physically consistent} representation of how the \textcolor{black}{propeller speeds} are converted into body wrenches~\cite{NASCIMENTO2019129,RashadEtAl2020}. 

For multirotors, this map is typically assumed \textcolor{black}{to be algebraic and static and is constructed} from nominal rotor poses with respect to the vehicle's center-of-mass location together with thrust and drag coefficients lumping the \textcolor{black}{aerodynamic effects} in the quasi-static operation \cite{actuationprop}. Moreover, the entries of the allocation map are not independent. Each propeller contributes a force–moment pair determined jointly by its unit thrust direction, moment arm, positive thrust and drag coefficients, and direction of rotation. These quantities must satisfy specific geometric and physical constraints \cite{hong2022geometric,franchi2026n5scalinglawtopological}: the thrust direction lies on the unit sphere, the moment arm belongs to its corresponding tangent space, the aerodynamic coefficients remain positive, and the generated force and moment vectors of each propeller are non-orthogonal. Additionally, \textcolor{black}{the full-actuation property} imposes surjectivity of that map.

In practice, however, state-dependent aerodynamic \textcolor{black}{interactions} \cite{10556890}, rotor-wake interference, interference between surfaces and the rotors' airflow, actuator degradation, manufacturing tolerances of the \textcolor{black}{propeller blades} and housing fixtures, and payload changes shifting the vehicle's CoM can produce substantial nonlinear modeling errors in this map \cite{DydekEtAl2013,SmeurEtAl2016,SpaansEtAl2024}. This resulting allocation uncertainty enters multiplicatively through the actuator commands, generating a structured, input-dependent wrench error; treating it as an independent additive disturbance can therefore obscure its coupling with the feedback law and its implications for closed-loop stability. It can also degrade the desired accuracy of task execution, reduce the available wrench authority, compromise closed-loop robustness, and even cause loss of contact during  interaction~\cite{VeenstraEtAl2026}. 

Hence, the allocation map should adapt its actuator geometry and aerodynamic coefficients in response to changes in the operating aerodynamics and structural conditions, such that the desired task performance is maintained while physical admissibility, interpretability, and the actuation property are preserved. It should therefore be treated as an evolving component of the closed-loop system instead of a fixed object blind to its environment. This perspective motivates our intrinsic adaptive-allocation framework that updates the allocation map directly on its natural manifold while ensuring closed-loop stability and satisfactory task performance.
\subsection{Related Work}
Adaptive control provides a systematic framework for maintaining closed-loop stability and achieving trajectory tracking in the presence of parametric uncertainty \cite{AnnaswamyFradkov2021}. Classical gradient-based adaptation laws, typically formulated in Euclidean parameter spaces, use tracking-error feedback to ensure stability and asymptotic tracking under suitable assumptions. To improve transient tracking performance, composite adaptation combines tracking-error feedback with a prediction-error signal, incorporating additional information about the mismatch between the predicted and measured system response \cite{SlotineLi1989}.

\textcolor{black}{Recent literature has extended} this framework to nonlinear configuration spaces. Adaptive geometric controllers on \(\mathrm{SO}(3)\) and \(\mathrm{SE}(3)\) estimate rigid-body inertia or reject unstructured disturbances without introducing attitude singularities \cite{Lee2013,GoodarziEtAl2015}. Neural-network and \(\mathcal{L}_1\) adaptation extend these designs to unknown wind fields and state-dependent lumped uncertainty with transient-performance guarantees \cite{BishebanLee2021,WuEtAl2025}. Related constructions compensate aerodynamic damping and complete inertia or decouple thrust-direction and yaw adaptation on their respective manifolds \cite{LiangEtAl2022,GamagedaraLee2022}. Furthermore, the importance of respecting parameter geometry has been recognized in robot identification and control \cite{TROEstimat}. In \cite{LeePark2018}, a natural Riemannian metric on the manifold of physically consistent inertial parameters improves robustness over Euclidean regularization, and the corresponding natural adaptive law preserves physical consistency smoothly while replacing a high-dimensional gain matrix by a small number of scalar gain choices \cite{LeeKwonPark2018}. In all of these works, however, the allocation map is assumed known, while uncertainty is assigned to the rigid-body dynamical parameters or to a lumped disturbance \cite{AnonioTCST}.

Adaptive control allocation has primarily addressed changing actuator effectiveness. Adaptive INDI estimates a changing control-effectiveness model online \cite{SmeurEtAl2016}. For multirotors,\textcolor{black}{ }\cite{FalconiEtAl2018} describes concurrent-learning and optimization-based schemes to estimate a diagonal rotor-effectiveness matrix such that \textcolor{black}{flight is maintained} after unknown degradation or failure. Similarly, recursive least squares, null-space excitation, and Kalman-filter/concurrent-learning combinations are implemented to update an effectiveness vector for overactuated vehicles, as illustrated in \cite{HafnerEtAl2023,LiEtAl2023,HafnerEtAl2024}. More recently, the authors in \cite{FranceschiniEtAl2026} have applied concurrent learning and recursive least squares to an uncertain control-effectiveness Euclidean matrix. Moreover, \cite{adaptiveTri} addresses aerodynamic drag uncertainty using adaptive sliding-mode control, while assuming a known input matrix and without guaranteeing the positivity of the aerodynamic coefficients. Weighted control allocation adapts a small set of pseudoinverse weights to enlarge the usable wrench domain of a planar hexacopter \cite{DucardHua2023}, while architecture-specific methods compensate center-of-gravity uncertainty through a tailored control allocator \cite{YangEtAl2025}. The controller in \cite{FloresEtAl2026} addresses uncertain rotor configuration by adapting auxiliary controller gains so the rotor wrench follows a reference. Although these methods establish the practical value of online allocation adaptation, none of the quantities adapted in these works \textcolor{black}{yields an estimate of} a \textcolor{black}{physically admissible} allocation map.

At the map level,\textcolor{black}{ }\cite{SpaansEtAl2024,VeenstraEtAl2026} fit an allocator from flight data. Despite yielding an improved allocation map, their offline Euclidean identification requires careful data collection, cannot continuously accommodate unforeseen or time-varying changes, hence demanding retraining when \textcolor{black}{aerodynamic conditions} change. Moreover, some methods learn the (residual) dynamics by combining first-principles models with data-driven components, such as neural networks \cite{jiahao2021knowledge, alharbat2025external,shi2019neural,bauersfeld2021neurobem} or Gaussian processes (GPs) \cite{torrente2021data},  \cite{saviolo2023learning}. Nevertheless, these methods come with several shortcomings: formal stability or convergence guarantees are either absent or rely on restrictive assumptions, large training datasets are required, they may generalize poorly out of their training distribution, and typically need retraining offline if the system or the operating conditions change. Finally, the learned residual does not indicate physical consistency of the allocation map.

\subsection{Contribution}
The literature therefore leaves a clear gap: geometric adaptive controllers generally assume a known allocation map, adaptive allocators tackle Euclidean effectiveness or inverse-map parameters, and data-driven identification remains predominantly offline and unaware of operating point changes. This work instead adapts the allocation map online on its natural manifold, ensuring coordinate-independent evolution of the estimates, physical interpretability, \textcolor{black}{estimator tuning with fewer gains}, preserved surjectivity, and closed-loop stability. In particular, we make the following contributions:
\begin{itemize}
    \item \emph{Natural geometry of admissible allocation maps.}
    We characterize the natural \textcolor{black}{rotor-parameter} manifold
    \(
        \mathcal{M}_{\Theta}
        =
        \left(T\mathbb{S}^{2}\times\mathbb{R}_{>0}^{2}\right)^{n}
    \),
    prove that \(\mathcal{A}:\mathcal{M}_{\Theta}\rightarrow\mathcal{M}_{A}\) is a global diffeomorphism where $\mathcal{M}_{A}$ is the allocation manifold, and introduce a Riemannian metric under which an intrinsic barrier projection preserves the map surjectivity. The metric uses only four physically meaningful gains rather than generic gains for all \(6n\) ambient matrix coordinates, significantly reducing \textcolor{black}{the gain-tuning burden}.

    \item \emph{Intrinsic adaptation with geometric tracking.}
    We integrate a tangent-space allocation update law, using the proposed metric, and a momentum-error filter with full-pose tracking on \(\mathrm{SE}(3)\). The resulting closed loop is guaranteed locally uniformly exponentially stable to a bounded-error tube, which collapses to the zero-error manifold for constant desired pose and constant true allocation.

\item \emph{Experimental validation.}
Three experiments validate the method during large-angle attitude maneuvers and translation at an inclined attitude, with initial rotor geometric and aerodynamic parameter randomized mismatches ranging between \(30\%\)-\(60\%\). Each adaptive run is compared with a fixed-map baseline. Across these experiments, adaptation reduces position and attitude RMS errors by up to \(86\%\) and \(92.0\%\), respectively, while \textcolor{black}{it reduces} the RMS moment and force components of the nominal-model allocation discrepancy by up to \(82.7\%\) and \(44\%\), respectively, and \textcolor{black}{reduces} the RMS values of the estimated residual force and moment by up to \(78.3\%\) and \(87.2\%\), respectively.

\end{itemize}

Section~II gives preliminaries, while the problem definition is laid out in Section~III. The framework is developed in Section~IV, and its stability guarantees are obtained in Section~V. We devote Section~VI to the validation. Afterwards, Section~VII concludes the paper. To streamline the presentation, Sections VIII-A through F collect the proofs.

\section{Preliminaries and Symbols}
\label{sec:preliminaries}
We collect the notation and lay out \textcolor{black}{the foundations needed} to describe the framework. Let $\R_{>0}:=(0,\infty)$, and $I_d$ denote the $d\times d$
identity matrix, and let
\(
\mathbb S_{++}^d
:=
\{P\in\R^{d\times d}:P=P^\top\succ0\}
\). For
\(
\delta c,\delta c'
\in T_c\mathbb{R}_{>0}\simeq\mathbb{R},
\) a Riemannian metric on ${R}_{>0}$ can be defined by
\begin{equation}
    \left\langle \delta c,\delta c'\right\rangle
=
\frac{\gamma}{c}\,\delta c\,\delta c',
\label{metricPositiv}
\end{equation}
with constant $\gamma>0$. The Euclidean inner product and norm are denoted by
$\langle\cdot,\cdot\rangle$ and $\|\cdot\|$, respectively.  For
matrices,
\(
\langle X,Y\rangle_F:=\tr(X^\top Y),
\|X\|_F:=\sqrt{\langle X,X\rangle_F},
\)
whereas $\|X\|$ denotes the induced Euclidean norm.  The operators
\(
\Skew(X):=\frac12(X-X^\top),
\Sym(X):=\frac12(X+X^\top)
\)
denote the skew-symmetric and symmetric parts of a square matrix $X$.
For a set $\mathcal S$ in a metric space,
\[
\dist(q,\mathcal S):=\inf_{\bar q\in\mathcal S}d(q,\bar q),
\]
where $d(.,.)$ is the distance function, i.e. $\dist(.,.)$ gives the shortest distance between a point $q$ and \textcolor{black}{the points} in the set. $U\Subset V$ means that $U$ is compact and contained in $V$.

$\SE\afmod{(3)}$ and $\SO(3)$ are\textcolor{black}{, respectively,} the special Euclidean group and the special orthogonal group while $\mathfrak{se}(3)$ and $\mathfrak{so}(3)$ are their Lie algebras. For $x\in\R^3$, $[x]_\times y=x\times y$. The hat and vee maps, which establish an isomorphism between $\R^6$ and $\mathfrak{se}(3)$, for a left-trivialized twist $V=
[\begin{smallmatrix}\omega\\v\end{smallmatrix}]\in\R^6$ are\textcolor{black}{, respectively,}
\(
\widehat V=
\left[\begin{smallmatrix}[\omega]_\times&v\\0&0\end{smallmatrix}\right]
\in\mathfrak{se}(3),
(\widehat V)^\vee=V.
\)
For $X,Y\in\R^6\simeq\mathfrak{se}(3)$ and $g\in\SE(3)$, define adjoint representations of $\SE(3)$ and its algebra as
\(
\Ad_gX:=(g\widehat Xg^{-1})^\vee,
\ad_XY:=[\widehat X,\widehat Y]^\vee.
\) Let $\Log:\SE(3)\supset\mathcal U\to\mathfrak{se}(3)$ be the Lie-group logarithm on a neighborhood $\mathcal U$ of $\Id_4$. If
\(
e:=\Log(g)^\vee,
\text{and }
\dot g=g\widehat V,
\)
then
\(
\dot e=\mathcal J(g) V,
\mathcal J(g):=J_r(e)^{-1},
\)
where $J_r$ is the right Jacobian of $\SE(3)$, computed by \(
J_r(V)
=
\sum_{n=0}^{\infty}
\frac{(-1)^n}{(n+1)!}\,\operatorname{ad}^n_{V}
\).  The map $\mathcal J$
is smooth on $\mathcal U$ and, in fact,
$\mathcal J(\Id_4)=\Id_6$. The left-invariant inertia Riemannian metric on $\SE(3)$ is
$\langle X,Y\rangle_I:=X^\top IY$.  Its left-trivialized
Levi-Civita connection is the bilinear map
\begin{equation}
\nabla_XY
:=
\frac12\left(
\ad_XY-I^{-1}
\left(\ad_X^\top IY+\ad_Y^\top IX\right)
\right).
\label{eq:LC_connection}
\end{equation}
\textcolor{black}{with the following identities}
\(
I\nabla_XX=-\ad_X^\top IX,\;
Y^\top I\nabla_XY=0.
\)

The two-sphere, its tangent space, and its tangent bundle are defined by \textcolor{black}{smooth embeddings} in $\R^3$ as
\(
S^2:=\{m\in\R^3:\|m\|=1\},
T_mS^2:=\{\xi\in\R^3:m^\top\xi=0\},
TS^2:=\{(m,\beta)\in\R^3\times\R^3:
\|m\|=1,\ m^\top\beta=0\}.
\)
Let $P_m:=\Id_3-mm^\top$. If 
$\varrho:t\mapsto(m(t),\beta(t))\in TS^2$ is a smooth curve, then a tangent
vector at $(m,\beta)$ can be represented by
\(
\xi:=\dot m\in T_mS^2, \text{along with }
\zeta:=P_m\dot\beta\in T_mS^2.
\)
Its ambient counterpart $(\dot m,\dot\beta)$ is recovered from
\(
\dot\beta=\zeta-(\beta^\top\xi)m
\), and $\dot m =\xi$.
Hence,
\(
T_{(m,\beta)}TS^2
:=
\left\{
(\xi,\dot\beta)\in\R^3\times\R^3:
m^\top\xi=0,\ 
m^\top\dot\beta+\beta^\top\xi=0
\right\}.
\)
In the representation $(\xi,\zeta)$, the Sasaki Riemannian metric is given by
\begin{equation}
    \left\langle(\xi_1,\zeta_1),(\xi_2,\zeta_2)\right\rangle_{TS^2}
:=
\xi_1^\top\xi_2+\zeta_1^\top\zeta_2.
\label{sask}
\end{equation}

Let $F:\mathcal M\to\mathcal N$ be a smooth map and let
$q\in\mathcal M$.  For $\xi\in T_q\mathcal M$, choose any smooth
curve $\gamma$ satisfying $\gamma(0)=q$ and $\dot\gamma(0)=\xi$.
The differential of $F$ at $q$ is the linear map
\begin{equation}
DF_q:T_q\mathcal M\to T_{F(q)}\mathcal N,
\quad
DF_q[\xi]
:=
\left.\frac{d}{dt}\right|_{t=0}F(\gamma(t)).
\label{eq:differential_definition}
\end{equation}
Thus $DF_q[\xi]$ is the directional derivative of $F$ at $q$ in
the direction $\xi$.  The notation $\mathrm dF_q[\xi]$ is used
interchangeably when $F$ is scalar valued. Hence, along a differentiable curve $\gamma(t)$,
\(
\dot F(\gamma(t)):=\frac{d}{dt}F(\gamma(t))=DF_{\gamma(t)}[\dot \gamma(t)]
\). Differentials satisfy the chain rule. If $\mathcal M$ is also Riemannian and $f:\mathcal M\to\R$ is smooth, the
Riemannian gradient is the unique vector
$\grad f(q)\in T_q\mathcal M$ satisfying
\begin{equation}
Df_q[\xi]
:=
\langle\grad f(q),\xi\rangle_q
\qquad
\forall\,\xi\in T_q\mathcal M.
\label{eq:riemannian_gradient_definition}
\end{equation} 
where $\langle *,*\rangle_q$ is a Riemannian metric on $\mathcal M$ at $q$. More generally, if
$L:T_q\mathcal M\to\R^r$ is linear, its metric adjoint
$L^*:\R^r\to T_q\mathcal M$ is defined by
\begin{equation}
\langle L^*y,\xi\rangle_q
=\langle y,L\xi\rangle_{\R^r}=
y^\top L\xi
\quad
\forall\,(\xi,y)\in T_q\mathcal M\times\R^r.
\label{eq:metric_adjoint_definition}
\end{equation}

We repeatedly make use of the following finite-dimensional set facts. Let
\(
B_\rho^{d_x}
:=
\{x\in\mathbb R^{d_x}:\|x\|<\rho\},
\)
and let \(U_\nu\subset\mathbb R^{d_\nu}\) be open. Choose an open
coordinate set \(\mathcal V\Subset U_\nu\), meaning that its closure
\(\overline{\mathcal V}\) is compact and satisfies
\(\overline{\mathcal V}\subset U_\nu\). Let
\(
F:U_x\times U_\nu\to\mathbb R^m
\)
be a \(C^1\) map, where
\(\overline{B_\rho^{d_x}}\subset U_x\), and suppose that
\(
F(0,\nu)=0,
\forall\,\nu\in\overline{\mathcal V}.
\)
Define
\(
L_F
:=
\max
\left\|D_xF(x,\nu)\right\|
\), where \(D_xF(x,\nu):\mathbb{R}^{d_x}\longrightarrow\mathbb{R}^{m}\) denotes the differential of \(F\) with
respect to \(x\), while \(\nu\) is fixed.
Continuity of \(D_xF\) and compactness of
\(\overline{B_\rho^{d_x}}\times\overline{\mathcal V}\) imply that
\(L_F<\infty\). Hence, the Lipschitz property is expressed as
\(
\|F(x,\nu)\|
\leq
L_F\|x\|,
\forall\,(x,\nu)
\in
\overline{B_\rho^{d_x}}\times\overline{\mathcal V}.
\)
Likewise, let
\(
P_N(\nu):U_\nu\to\mathbb S_{++}^r
\)
be continuous. Define
\(
\underline{p}
:=
\min_{\nu\in\overline{\mathcal V}}
\lambda_{\min}\bigl(P_N(\nu)\bigr),
\overline{p}
:=
\max_{\nu\in\overline{\mathcal V}}
\lambda_{\max}\bigl(P_N(\nu)\bigr).
\)
Then
\(
0<\underline{p}\leq\bar p<\infty,
\)
and
\(
\underline{p}\Id_r
\preceq
P_N(\nu)
\preceq
\bar p\Id_r,
\forall\,\nu\in\overline{\mathcal V}.
\)

A smooth map $h:\mathcal M\to\R^r$, where $\mathcal M$ is a smooth manifold of dimension $d\geq r$, is a submersion at
$q\in\mathcal M$ if
\(
\rank Dh_q=r,
\)
equivalently, if $Dh_q:T_q\mathcal M\to\R^r$ is surjective. A
point $y\in\R^r$ is a regular value of $h$ if $h$ is a
submersion at every point of $h^{-1}(y)$.  The regular-value theorem states that
\(
\mathcal C:=h^{-1}(y)
\)
is an embedded submanifold of dimension $d-r$, with
\(
T_q\mathcal C=\ker Dh_q,
N_q\mathcal C
:=(T_q\mathcal C)^\perp
=\operatorname{range}(Dh_q^*).
\) If $h$ is a submersion at $q\in\mathcal M$, the submersion theorem and the inverse-function theorem provide an open neighborhood
$U_q \subset\mathcal M$ of $q$ on which a smooth map
\(
\psi:U_q\to U_\nu\subset\R^{d-r}
\), with $d_v=d-r$, exists
such that
\begin{equation}
\Phi(q):=(h,\psi):
U_q\to U_\eta\times U_\nu
\end{equation}
is a local diffeomorphism, with $U_\eta \subset \R^r$. Hence,
\(
D\Phi_q=
\left[\begin{smallmatrix}
Dh_q\\D\psi_q
\end{smallmatrix}\right]:T_q\mathcal M\to\R^r\times\R^{d-r}
\)
is a linear isomorphism in a sufficiently small neighborhood. 
Thus $h$ supplies the transverse coordinates whilst $\psi$
supplies coordinates along the level sets of $h$.
\section{problem formulation}
Let the dynamics of a fully-actuated multirotor, expressed at a body-frame located at its CoM and denoted by the subscript $_b$, be described by 
\begin{equation}
\begin{aligned}
\dot g_b
&=g_b\widehat V_b,\\
I\dot V_b
&=\operatorname{ad}_{V_b}^{\top}IV_b+W_{\text{grav}}(g_b)+A(\Theta)u,\\
\dot\Theta
&=q_\Theta(t,\Theta)
\end{aligned}
\label{eq:plant_dynamics}
\end{equation}
where $g_b\in\SE(3)$ is the pose and $ V_b\in\R^{6}$ is its left-trivialized twist, $I \in \mathbb S_{++}^6$ is the inertia tensor, $W_{\text{grav}}$ is the gravity wrench,
\(
\theta_j
=
\left(m_j,\beta_j,c_{f,j},c_{\tau,j}\right)
\) parameterizes the unknown geometry and aerodynamic coefficients of propeller $j$, with $m_j\in S^2$ denoting \afmod{the direction of its thrust force}, $\beta_j\in T_{m_j}S^2$ \afmod{representing the}  moment-arm \afmod{of the thrust force with respect to the CoM}, $c_{f,j},c_{\tau,j}\in\mathbb{R}_{>0}$ symbolizing its thrust and drag coefficients. Thus, \(
\Theta=(\theta_1,\ldots,\theta_n)
\in\mathcal M_\Theta
:=
\left(TS^2\times\mathbb R_{>0}^2\right)^n
\) with \(n\geq6\) denoting the number of propellers and $q_\Theta(t,\Theta)$ its unknown dynamics. $ A:\mathcal M_\Theta\longrightarrow\mathcal M_A$ is the allocation map where \(\mathcal M_A =
\left\{ A= [a_1\ \cdots\ a_n]\in\R^{6\times n}:
a_j\in\mathcal C_{k_j}
,\sigma_{\text{min}}(A)\neq 0 \right\}\) with
\(\resizebox{0.985\columnwidth}{!}{$\displaystyle
\mathcal C_{k_j}
=
\left\{
\left[\begin{smallmatrix}a_{\tau,j}\\a_{f,j}\end{smallmatrix}\right]
=
\left[\begin{smallmatrix}
c_{f,j}\beta_j-k_jc_{\tau,j}m_j\\
c_{f,j}m_j
\end{smallmatrix}\right]\in\R^6:
-k_j a_{\tau,j}^\top a_{f,j}>0
\right\}
$}\). \(
u=\operatorname{col}(u_j):=\operatorname{col}(\omega_1|\omega_1|,\ldots,\omega_n|\omega_n|)
\in \R ^{n}
\) is the vehicle input
with \(\omega_j\) being the angular-speed of propeller \(j\). The problem can be formally defined as follows. 
\begin{definition2*}
Consider the plant \eqref{eq:plant_dynamics}, and let \(g_d(t)\in\SE(3)\) be a desired pose trajectory with \(V_d=(g_d^{-1}\dot g_d)^\vee\). Define the pose and twist tracking errors as \(e_g:=\Log(g_d^{-1}g_b)^\vee\) and \(e_V:=V_b-\Ad_{g_b^{-1}g_d}V_d\), respectively. Let the feedforward hovering wrench be \(W_r^\star(t):=\mathbb I(\dot V_d+\nabla_{V_d}V_d)-W_{\mathrm{grav}}(g_d)\), and define the wrench residual \(h:\mathbb R_{\geq0}\times\mathcal M_\Theta\times\mathcal M_\Theta\to\R^6\) by
\[
h(t,\widehat\Theta,\Theta)
:=
\bigl(\Id_6-A(\Theta)A(\widehat\Theta)^\dagger\bigr)
W_r^\star(t),
\]
where \(\widehat\Theta\in\mathcal M_\Theta\) and \(A(\widehat\Theta)\in \mathcal M_A\) has full row rank.

Find a continuous feedback law \(u=\alpha_1(t,g_b,V_b,\widehat\Theta)\in\R^n\), together with \(\dot{\widehat\Theta}=\alpha_2(t,g_b,V_b,\widehat\Theta,u)\in T_{\widehat\Theta}\mathcal M_\Theta\), such that, given \(\|\dot\Theta(t)\|\leq\ell\) and \(\|\dot W_r^\star(t)\|\leq\ell_w\), the closed-loop error \(\varepsilon(t):=\bigl(\|e_g(t)\|^2+\|e_V(t)\|^2+\|h(t,\widehat\Theta(t),\Theta(t))\|^2\bigr)^{1/2}\) converges locally uniformly exponentially to a tube \(\mathcal T_{\ell,\ell_w}(t):=\{\varepsilon(t)\leq\rho_{\ell,\ell_w}\}\), whose radius \(\rho_{\ell,\ell_w}:=c_\Theta\ell+c_w\ell_w\) is proportional to \(\ell\) and \(\ell_w\), for some fixed coefficients \(c_\Theta,c_w>0\). Precisely, there exist constants \(c\geq1\), \(\lambda>0\), and \(r>0\) such that every initial condition satisfying \(\dist(\varepsilon(t_0),\mathcal T_{\ell,\ell_w})<r\) yields, for all \(t\geq t_0\)
\[
\dist(\varepsilon(t),\mathcal T_{\ell,\ell_w})
\leq
c e^{-\lambda(t-t_0)}
\dist(\varepsilon(t_0),\mathcal T_{\ell,\ell_w}),
\]

If \(\ell=\ell_w=0\), then \(\rho_{0,0}=0\), and the tube reduces to the zero-error manifold \(\mathcal E(t):=\{(g_b,V_b,\widehat\Theta,\Theta):g_b=g_d(t),\ V_b=V_d(t),\ h(t,\widehat\Theta,\Theta)=0\}\). Consequently, \(\varepsilon(t)\leq c e^{-\lambda(t-t_0)}\varepsilon(t_0)\), and the pose, twist, and wrench-residual errors converge locally uniformly exponentially to zero. 
\end{definition2*}
\section{Geometric Adaptive Control Architecture}
\label{sec:concurrent_architecture}
\begin{figure*}[!t]
    \centering
    \includegraphics[width=0.96\linewidth]{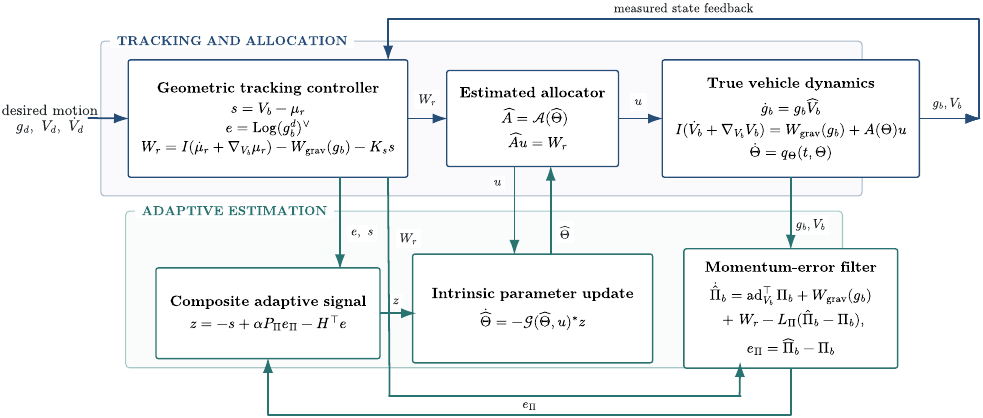}
    \caption{Block diagram of the proposed framework. The upper loop generates the reference wrench \(W_r\) and
realizes it through the adapted allocation map \(\widehat A\). The
lower loop combines the momentum-filter error with the pose and tracking errors to intrinsically update \(\widehat\Theta\).}
    \label{fig:blockdiagramFramework}
\end{figure*}

In this section, we present the control framework illustrated in Fig.~\ref{fig:blockdiagramFramework}. The controller, described in Proposition~\ref{prop:tracking_control}, uses exponential coordinates on $\SE(3)$ and left-invariant twists to generate the desired wrench reference, independent of the allocation map. To realize this desired wrench reference into propeller speeds commanded to the low-level propellers' speed controllers, the pseudoinverse allocator \eqref{eq:geometric_control_law} employs the allocation-map estimates provided by the adaptive law in Proposition~\ref{AdaptiveProp}, which is based on the parameter-manifold metric derived in Lemma~\ref{lem:parameter-manifold-metric}. To preserve the full actuation of the map, Lemma~\ref{lem:projection_preserves_surjectivity} establishes a barrier-based projection, that is of minimal distance with respect to this metric and becomes active only if the estimate is about to leave a prescribed set. This ensures that the estimated allocation matrix retains full rank throughout adaptation. Section \ref{sec:joint_convergence} constructs the closed-loop under that controller and adaptive law interconnection and proves its local exponential stability.

Let the subscript $_d$ denote the desired frame whereas $\hat *$ signifies estimates of $*$.
Given a desired pose trajectory $g_d(t)\in\SE(3)$ whose desired left-invariant twists are $V_d=(g_d^{-1}\dot g_d)^\vee$ and $\dot V_d=\left(g_d^{-1}\ddot g_d-(\widehat V_d)^{\,2}\right)^\vee$. Define the relative pose error \(g^d_b:=g_d^{-1}g_b\) whose representation in exponential coordinates \(e:=\Log(g^d_b)^\vee\in \R^6\). Its error velocity twist is \(V^b_d:=\Ad_{g^b_d}V_d\) while its acceleration is computed by \(\dot {V}^b_d=\Ad_{g^b_d}\dot V_d+\ad_{V^b_d} V_b\). Now, the next proposition develops the controller. 
\begin{prop}[Geometric tracking control]
\label{prop:tracking_control}
If \(\hat A\) has full row rank, i.e. $\hat A \in \mathcal M_A$, then this control law \begin{equation}
u
=
\hat A^\dagger 
W_r,
\label{eq:geometric_control_law}
\end{equation}
where $\hat A^\dagger$ is the Moore–Penrose inverse, and $W_r$ is the desired wrench reference given by \[W_r(s,e) = I\left(
\dot  \mu_r+\nabla_{V_b} \mu_r
\right)
-W_{\text{grav}}(g_b)-K_s s,\] where $K_s\in\mathbb S_{++}^6$, $\nabla_{*}\#$ denotes the Levi-Civita connection of $\langle *,\#\rangle_I$, \(\mu_r:=V^b_d-K_e e\) is the reference velocity twist with \(K_e \in \mathbb S_{++}^6\) and \(s:=V_b-\mu_r\) its tracking surface, renders the closed-loop dynamics of \eqref{eq:plant_dynamics} to be 
\begin{equation}
\begin{aligned}
\dot e
&=
\mathcal J(\exp{(e^\wedge)})(s-K_e e),
\\
I\dot{s}
&=
-I\nabla_s s
-I\nabla_{V_d^b}s
+I\nabla_{K_e e}s
-K_s s
-\rho(\widehat\Theta,\Theta,W_r),\\
\dot\Theta
&=q_\Theta(t,\Theta),
\end{aligned}
\label{eq:closed_plant_dynamics}
\end{equation}
where $\rho(\widehat{\Theta},\Theta,W_r) :=(\Id_6-A(\Theta) A(\widehat \Theta)^\dagger) 
W_r$ is a matched disturbance emerging from the allocation uncertainty.
\end{prop}
\begin{proof}
     See Section~\ref{proptracking}.
\end{proof}
\subsection{Geometry of the allocation update law}
To present the adaptation law, we first need to introduce a metric on $\mathcal M_\Theta$ with respect to which our proposed gradient-based law is computed. The following lemma \ref{lem:parameter-manifold-metric} describes this metric which is a product metric constructed from the metrics of the constituents of $\mathcal M_\Theta$. Furthermore, the adaptation law additionally adjusts its estimates based on how close they are from leaving a desired prescribed barrier set. The intent of this set is to render the allocation matrix estimates continuously full-rank and ultimately bounded. Towards this end, this law thus makes use of the Riemannian projection, illustrated in Lemma \ref{lem:projection_preserves_surjectivity}, to safeguard surjectivity of the allocation map by making a desired prescribed barrier set forward-invariant under motions in the tangent space of $\mathcal M_\Theta$.

Let the tangent perturbations \(
\delta c_{f}
\in T_{c_{f}}\mathbb{R}_{>0}\simeq\mathbb{R}\) and \(
\delta c_{\tau}
\in T_{c_{\tau}}\mathbb{R}_{>0}\simeq\mathbb{R}
\) be associated to every \(
c_{f}\in\mathbb{R}_{>0}\) and \(c_{\tau}\in\mathbb{R}_{>0}
\), respectively. The next lemma defines the metric. 
\begin{lemma}[Riemannian metric on the parameter manifold $\mathcal M_\Theta$]
\label{lem:parameter-manifold-metric}
Given $n$-tangent vectors  
\(
\delta\theta_j
:=(\xi_j,\zeta_j,\delta c_{f,j},\delta c_{\tau,j}),
\delta\theta_j'
:=(\xi_j',\zeta_j',\delta c_{f,j}',\delta c_{\tau,j}') \in T_{(m_j,\beta_j)}TS^2
\times\mathbb{R}\times\mathbb{R},
\) where $j\in\{1,\dots, n\}$,
this bilinear form 
\begin{equation}
\begin{split}
g_\Theta(\delta\Theta,\delta\Theta')&:=\langle\delta\Theta,\delta\Theta'\rangle_{\mathcal M_\Theta}
=\sum_{j=1}^n\Bigg(
\gamma_{m,j}\xi_j^\top\xi_j'
+\gamma_{\beta,j}\zeta_j^\top\zeta_j'\\
&+\frac{\gamma_{f,j}}{c_{f,j}}\,
\delta c_{f,j}\delta c_{f,j}'
+\frac{\gamma_{\tau,j}}{c_{\tau,j}}\,
\delta c_{\tau,j}\delta c_{\tau,j}'
\Bigg),
\end{split}
\label{eq:parameter_product_metric}
\end{equation}
where all $\gamma_{*,j}>0$, is a Riemannian metric on \( \mathcal M_\Theta\) at $\Theta$.
\end{lemma}
\begin{proof}
     See Section~\ref{lemmaMetric}.
\end{proof}
\begin{figure*}[t]
    \centering
    \includegraphics[width=1\linewidth]{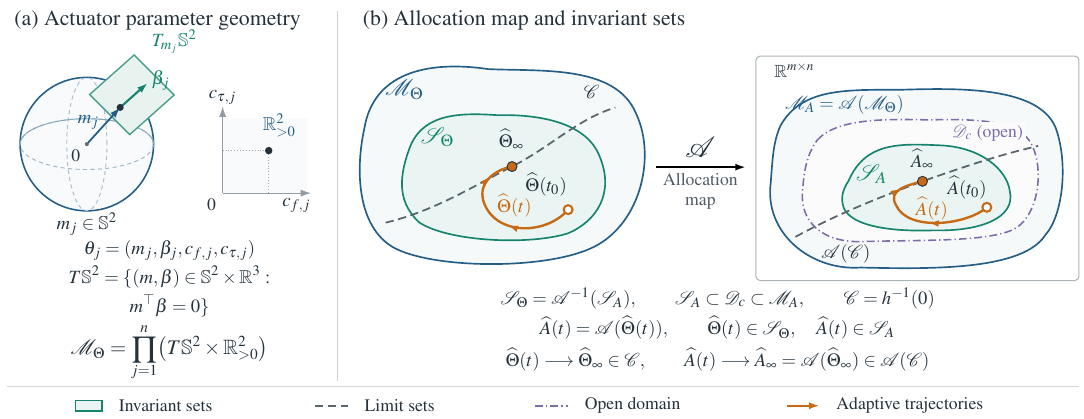}
   \caption{Geometry of the structured parameter manifold and its allocation image. (a) For actuator \(j\), the direction \(m_j\in\mathbb S^2\), the tangent parameter \(\beta_j\in T_{m_j}\mathbb S^2\), and the positive coefficients \(c_{f,j},c_{\tau,j}\in\mathbb R_{>0}\) define the product manifold \(\mathcal M_\Theta=\prod_{j=1}^{n}(T\mathbb S^2\times\mathbb R_{>0}^{2})\). (b) The allocation map \(\mathcal A\) maps \(\mathcal M_\Theta\) onto \(\mathcal M_A=\mathcal A(\mathcal M_\Theta)\), with compact \(\mathcal S_A\subset\mathcal D_c\subset\mathcal M_A\) and \(\mathcal S_\Theta=\mathcal A^{-1}(\mathcal S_A)\). The corresponding trajectories satisfy \(\widehat A(t)=\mathcal A(\widehat\Theta(t) \in \mathcal S_\Theta)\in \mathcal S_A\) by forward invariance of $\mathcal S_\Theta$ and $\mathcal S_A$, and converge to \(\widehat\Theta_\infty\in\mathcal C=h^{-1}(0)\) and \(\widehat A_\infty=\mathcal A(\widehat\Theta_\infty \in\mathcal A(\mathcal C))\), respectively, as proven in Theorem 1.}
    \label{fig:adaptiveGeometry}
\end{figure*}
Now, this Lemma \ref{lem:projection_preserves_surjectivity} uses the developed metric \eqref{eq:parameter_product_metric} to derive a minimal orthogonal projection, with respect to that metric, that makes the barrier set, inside which the adaptive allocation estimates live, forward invariant. We \textcolor{black}{begin by formulating} the barrier set. Let
\(
(\mathcal M_\Theta,g_\Theta)
\)
be a finite-dimensional Riemannian manifold and let
\(
\mathcal A:
\mathcal M_\Theta
\longrightarrow
\mathbb R^{m\times n},
\; n\geq m,
\)
be a continuously differentiable map. Given constants
\(0<\sigma_-<\sigma_+\), \(\sigma_i(A)\) with \(i=\{1,\ldots,m\}\) denoting the singular values of the matrix \(A:=\mathcal A(\Theta) \in\mathbb R^{m\times n}\), and the open subset
\(
\mathcal D_c
=
\left\{
A\in\mathbb R^{m\times n}:
\sigma_-<
\sigma(A)
<
\sigma_+
\right\},
\) define the barrier function $B: \mathcal D_c\to \R$ by
\(
B(A)
:=
-\log\det Q_-(A)
-\log\det Q_+(A),
\)
where
\(
Q_-(A):=AA^\top-\sigma_-^2I_m,
\;
Q_+(A):=\sigma_+^2I_m-AA^\top.
\) This function can thus be used to introduce the barrier set 
\(
\mathcal S_A
:=
\left\{
A\in\mathcal D_c:
B(A)\leq B_{\max}
\right\}
\subset\mathcal D_c
\), which is a compact level set of $\mathcal D_c$, with \(B_{\max}\) a finite constant. Its preimage is
\(
\mathcal S_\Theta
:=
\mathcal A^{-1}(\mathcal S_A)
=
\left\{
\Theta\in\mathcal M_\Theta:
\phi(\Theta)\leq B_{\max}
\right\}
\) where \(
\phi:=B\circ\mathcal A \in \R
\). Fig.~\ref{fig:adaptiveGeometry} visualizes the different sets involved in this lemma.
\begin{lemma}[Forward-invariance of a compact set]
\label{lem:projection_preserves_surjectivity}
Given a convex set \(
\mathcal K_B(\Theta)
:=
\left\{
X\in T_{\Theta}\mathcal M_\Theta:
\mathrm d\phi_{\Theta}[X]
\leq
\psi( A)
\right\},
\) where $d\phi_{\Theta}[X]=g_{\Theta}(q_B,X)$,  \(
q_B
:=
\operatorname{grad}_{\Theta}\phi
\in T_{\Theta}\mathcal M_\Theta
\), and
\(
\psi( A)
:=
\kappa_B
\bigl(
B_{\max}-B( A)
\bigr),
\)
with a constant $\kappa_B\geq0$, and a vector \(X^0 \in T_{\Theta}\mathcal M_\Theta\). Then, the following statements hold.
\begin{enumerate}

\item The \textcolor{black}{tangent} vector \(X^p
:=
\underset{X\in \mathcal K_B(\Theta)}
{\operatorname{argmin}}\;
\frac12
\left\|X-X^0\right\|_{\Theta}^{2},
\)
where
\(
\|X\|_{\Theta}
:=
\sqrt{g_{\Theta}(X,X)}
\),
 \textcolor{black}{is} the unique global Riemannian projection of
\(X^0\) onto the set
\(\mathcal K_B(\Theta)\), making it the closest element  in the set $\mathcal K_B(\Theta)$ to \(X^0\) under the metric $g_\Theta$.  It is obtained from 
\begin{equation}
\resizebox{0.9\columnwidth}{!}{$\displaystyle
X^p
=
\begin{cases}
X^0,
&
X^0\in \mathcal K_B(\Theta),
\\[3mm]
X^0
-
\dfrac{
\mathrm d\phi_{\Theta}[X^0]
-
\psi( A)
}{
\mathrm d\phi_{\Theta}[q_B]
}
q_B,
&
X^0\notin \mathcal K_B(\Theta),
\end{cases}
\label{eq:generic_projected_vector} $}
\end{equation}
where 
\(
\mathrm d\phi_{\Theta}[q_B]
:=
\|q_B\|_{\Theta}^{2}>0 \;\forall X^0\notin \mathcal K_B(\Theta)
\).

\item If $A(t_0)\in\mathcal S_A$ and $\dot{\Theta}(t)=X^p(t)$ $\forall t\geq t_0$, then  $A(t)\in\mathcal S_A$ $\forall t\geq t_0$, i.e. the set $\mathcal S_A$ is forward-invariant and $A(t)$ is uniformly bounded.
\end{enumerate}
\end{lemma}
\begin{proof}
     See Section~\ref{lemmaProj}.
\end{proof}
\subsection{The allocation update law implementation}
The law consists of a metric-gradient update driven by measurements from an error signal \(z\in\mathbb R^6\), combining the pose and velocity tracking errors with the momentum error, and from the measured input \(u\in\mathbb R^n\). It is obtained from the gradient of the cost
\(
  J_{u,z}(\widehat\Theta)
  :=
  z^\top\mathcal A(\widehat\Theta)u.
\)
For every
\(X\in T_{\widehat\Theta}\mathcal M_\Theta\), its differential satisfies
\(
  \mathrm dJ_{u,z}(\widehat\Theta)[X]
  =
  z^\top
  D\mathcal A_{\widehat\Theta}[X]u=
  g_{\widehat\Theta}
  \left(
    \mathcal G(\widehat\Theta,u)^*z,
    X
  \right),
\)
where $\mathcal G(\widehat\Theta,u)^*z$ is the Riemannian gradient on $\mathcal M_\Theta$. Thus, the update law 
$   \dot{\widehat\Theta} 
  =
  -\mathcal G(\widehat\Theta,u)^*z
  =
  -\operatorname{grad}
  J_{u,z}(\widehat\Theta)$
can be seen as the steepest-descent direction of
\(J_{u,z}\) on \(\mathcal M_\Theta\) with respect to the metric
\(g_{\widehat\Theta}\). Indeed, whenever
\(\operatorname{grad}J_{u,z}(\widehat\Theta)\neq0\), one has the direction of this update law satisfying
\(
  \operatorname{arg\,min}_{
    X\in T_{\widehat\Theta}\mathcal M_\Theta,\;
    \|X\|_{\widehat\Theta}=1
  }
  \mathrm dJ_{u,z}(\widehat\Theta)[X]
\). This particular choice of \(\dot{\widehat\Theta}\) is derived from the Lyapunov analysis of Theorem~\ref{thm:robust_tube_stability} to ensure closed-loop stability under unknown allocation.

To construct the error signal, consider first this momentum filter for the system in \eqref{eq:plant_dynamics}
\begin{equation}
\dot{\hat\Pi}_b
=
\ad_{V_b}^\top \Pi_b + W_{\text{grav}}(g_b) + A(\widehat\Theta) u - L_\Pi(\hat\Pi_b-\Pi_b),
\label{eq:filter}
\end{equation}
where $\Pi_b=IV_b$ is the vehicle momentum, $\hat\Pi_b$ its estimate, and $-L_\Pi$ is Hurwitz. Thus, the composite error signal that drives the estimator update can be computed from
\begin{equation}
z := -s + \alpha P_\Pi e_\Pi - H^\top e
\label{eq:z}
\end{equation} 
where $\alpha>0$, $H\in\R^{6\times6}$, \(e_\Pi := \hat\Pi_b-\Pi_b\), and $P_\Pi,Q_\Pi \in \mathbb S_{++}^6$ are chosen such that
\(
L_\Pi^\top P_\Pi + P_\Pi L_\Pi = Q_\Pi
\). Proposition~\ref{AdaptiveProp} gives the metric-adjoint implementation of the adaptive law.
\begin{prop}[Intrinsic Allocation Update]
\label{AdaptiveProp}
 Given $z=\begin{bmatrix}
z_\tau\\ z_f
\end{bmatrix}
\in\R^6$ and $u \in \R^n$, consider the intrinsic parameter update law constructed from setting the gradient $\dot{\widehat\Theta}$ as \begin{equation}
        \dot{\widehat\Theta}
:=-\mathcal G(\widehat\Theta,u)^*z=X^p
\label{adaptivelawComplete}
    \end{equation}
where $X^p$ \eqref{eq:generic_projected_vector} \textcolor{black}{is} computed from
{\small{\(X_j^0
:=
-u_j
\left(
\frac{l_{m,j}}{\gamma_{m,j}},
\frac{l_{\beta,j}}{\gamma_{\beta,j}},
\frac{\widehat c_{f,j}}{\gamma_{f,j}}\,l_{f,j},
\frac{\widehat c_{\tau,j}}{\gamma_{\tau,j}}\,l_{\tau,j}
\right)\)}}, and \(q_{B,j}
:=
\left(
\frac{r_{m,j}}{\gamma_{m,j}},
\frac{r_{\beta,j}}{\gamma_{\beta,j}},
\frac{\widehat c_{f,j}}{\gamma_{f,j}}\,r_{f,j},
\frac{\widehat c_{\tau,j}}{\gamma_{\tau,j}}\,r_{\tau,j}
\right)\), with $l$ given by \[
\begin{aligned}
l_{m,j}
&\coloneqq
\widehat P_j
\left[
\widehat c_{f,j}z_f
-k_j\widehat c_{\tau,j}z_\tau
-\widehat c_{f,j}
\bigl(\widehat m_j^\top z_\tau\bigr)\widehat\beta_j
\right],\\
l_{\beta,j}
&\coloneqq
\widehat c_{f,j}\widehat P_jz_\tau,\;
l_{f,j}
\coloneqq
\widehat\beta_j^\top z_\tau
+\widehat m_j^\top z_f,\;
l_{\tau,j}
\coloneqq
-k_j\widehat m_j^\top z_\tau,
\end{aligned}
\]
whereas $r$ is obtained from \[
\begin{aligned}
r_{m,j}
&\coloneqq
\widehat P_j
\left[
\widehat c_{f,j}e_{f,j}
-k_j\widehat c_{\tau,j}e_{\tau,j}
-\widehat c_{f,j}
\bigl(\widehat m_j^\top e_{\tau,j}\bigr)
\widehat\beta_j
\right],\\
r_{\beta,j}
&\coloneqq
\widehat c_{f,j}\widehat P_je_{\tau,j},\;
r_{f,j}
\coloneqq
\widehat\beta_j^\top e_{\tau,j}
+\widehat m_j^\top e_{f,j},\;
r_{\tau,j}
\coloneqq
-k_j\widehat m_j^\top e_{\tau,j},
\end{aligned}
\]
where $e_j=[e_{\tau,j}\;e_{f,j} ]$ is the $j$-th column of \(E
=2\left(Q_+^{-1}-Q_-^{-1}\right)\widehat A
\in\mathbb R^{6\times n}\). The differentials of $\phi$, defined in Lemma \ref{lem:projection_preserves_surjectivity}, at $\widehat \Theta$ in the directions of $X^0$ and $q_{B}$ are, respectively 
\begin{equation}
\resizebox{0.9\columnwidth}{!}{$\displaystyle
\begin{aligned}
    \mathrm{d}\phi_{\widehat{\Theta}}[X^0]
&=
-\sum_{j=1}^{n}u_j
\left(
\frac{r_{m,j}^{\top}l_{m,j}}{\gamma_{m,j}}
+
\frac{r_{\beta,j}^{\top}l_{\beta,j}}{\gamma_{\beta,j}}
+
\frac{\widehat{c}_{f,j}}{\gamma_{f,j}}\,r_{f,j}l_{f,j}
+
\frac{\widehat{c}_{\tau,j}}{\gamma_{\tau,j}}\,r_{\tau,j}l_{\tau,j}
\right) \\
    \mathrm{d}\phi_{\widehat{\Theta}}[q_{B}]
&=\sum_{j=1}^{n}
\left(
\frac{\left\|r_{m,j}\right\|^{2}}{\gamma_{m,j}}
+
\frac{\left\|r_{\beta,j}\right\|^{2}}{\gamma_{\beta,j}}
+
\frac{\widehat{c}_{f,j}}{\gamma_{f,j}}\,r_{f,j}^{2}
+
\frac{\widehat{c}_{\tau,j}}{\gamma_{\tau,j}}\,r_{\tau,j}^{2}
\right)
\end{aligned} $} \end{equation}
where $\gamma_{*,j}>0$ and $\widehat P_j:=I_3-\widehat m_j\widehat m_j^\top$ is the orthogonal projector on $S^2$. \textcolor{black}{The following statements hold:}
\begin{enumerate}
\item Every solution initialized in \(\mathcal M_\Theta\)
remains in \(\mathcal M_\Theta\).

\item The adaptive law defines a strictly dissipative relation between the error
\(z\) and the allocation-induced variation of the input wrench 
\(
W_{u,\delta\Theta}
=
D\mathcal A_{\widehat\Theta}
[\dot{\widehat\Theta}]u,
\)
since
\[
z^\top
W_{u,\delta\Theta}
<0 
\]
\end{enumerate}
\end{prop}
\begin{proof}
     See Section~\ref{PropAdapt}.
\end{proof}

\section{Closed-Loop Stability Analysis}
\label{sec:joint_convergence}
This section analyzes the closed-loop interconnection of the geometric tracking controller \eqref{eq:geometric_control_law}, momentum filter \eqref{eq:filter}, and adaptive allocation law \eqref{adaptivelawComplete}. Proposition~\ref{prop:transverse_coordinate_representation} characterizes the zero-error equilibrium manifold, derives a local representation of the closed-loop dynamics, and, \textcolor{black}{when the desired reference wrench and true allocation are time varying, provides} a Lyapunov condition for the existence of a forward-invariant error tube of the closed-loop system. Theorem~\ref{thm:robust_tube_stability} then establishes local uniform exponential stability of this tube, whose size depends on the rates of variation of the true allocation parameters and the reference wrench.
\subsection{Closed-loop system and its equilibrium}
We describe the equilibrium structure using the instantaneous zero-residual manifold $\widehat{\mathcal M}_\Theta^\star(t,\Theta)$. The residual coordinate $\eta=h(t,\widehat\Theta,\Theta)$ captures deviations from this manifold, while complementary coordinates $\nu$ parameterize it locally. Proposition~\ref{prop:transverse_coordinate_representation} derives the resulting closed-loop dynamics and provides a Lyapunov condition for a locally forward-invariant error tube under bounded variation of $\Theta$ and $W_r^\star$.

Let \(d_\Theta:=\dim\mathcal M_\Theta\geq6\) and
\(x:=\operatorname{col}(e,s,e_\Pi)\in\mathbb R^{18}\).
Write \(W_r=W_r(t,x)\) and define
\(W_r^\star(t):=W_r(t,0)\). Introduce the allocation mismatch
operator
\(E_A(\widehat\Theta,\Theta):=
\Id_6-A(\Theta)\widehat A(\widehat\Theta)^\dagger\),
so that
\(\rho(\widehat\Theta,\Theta,W_r)
=E_A(\widehat\Theta,\Theta)W_r\).
Define
\(h:T\times\mathcal U_{\widehat\Theta}\times\mathcal U_\Theta
\to\mathbb R^6\) by
\(h(t,\widehat\Theta,\Theta):=
E_A(\widehat\Theta,\Theta)W_r^\star(t)\), where \(T\) signifies the time interval, and
\(\mathcal U_{\widehat\Theta},\mathcal U_\Theta
\subset\mathcal M_\Theta\) are open neighborhoods of the estimated and true parameters. For each \(t\) and \(\Theta\), let
\(\widehat{\mathcal M}_\Theta^\star(t,\Theta)\)
be the set of estimates
\(\widehat\Theta\in\mathcal U_{\widehat\Theta}\)
satisfying \(h(t,\widehat\Theta,\Theta)=0\).

Given a smooth map
\(\psi:\mathcal U_{\widehat\Theta}\to\mathbb R^{d_\Theta-6}\),
consider the coordinate transformation
{\small{\begin{equation}
\begin{aligned}
\Phi:
(t,x,\widehat\Theta,\Theta)
&\longmapsto
\bigl(t,x,h(t,\widehat\Theta,\Theta),
\psi(\widehat\Theta),\Theta\bigr)
=(t,x,\eta,\nu,\Theta).
\end{aligned}
\label{eq:time_varying_coordinate_transformation}
\end{equation}}}
Whenever this map is a diffeomorphism, the estimate $\widehat\Theta$ can be expressed as
\(\widehat\Theta=\varphi(t,\eta,\nu,\Theta)\), yielding the residuals rewritten as \(\overline E_A(t,\eta,\nu,\Theta):=
E_A(\varphi(t,\eta,\nu,\Theta),\Theta)\)
and
\(\overline\rho(t,x,\eta,\nu,\Theta):=
\overline E_A(t,\eta,\nu,\Theta)W_r(t,x)\). Moreover, in these coordinates, define
\(K_N:=
D_{\widehat\Theta}h(t,\widehat\Theta,\Theta)
\circ\mathcal G(\widehat\Theta,W_r)^*\),
\(K_\Theta:=D_\Theta h(t,\widehat\Theta,\Theta)\),
and
\(N_T:=D\psi_{\widehat\Theta}
\circ\mathcal G(\widehat\Theta,W_r)^*\),
evaluated at
\(\widehat\Theta=\varphi(t,\eta,\nu,\Theta)\). Evaluation at \(\eta=0\) places the estimate on
\(\widehat{\mathcal M}_\Theta^\star(t,\Theta)\). For each \(t\) and \(\Theta\), the coordinate \(\nu\) locally
parameterizes directions tangent to the level sets of \(\eta\), with tangent
space \(T_{(0,\nu)}\left\{(\eta,\nu):\eta=0\right\}
=\ker D_{(\eta,\nu)}\eta
=\{0\}\times\mathbb R^{d_\Theta-6}\) in the transformed
coordinates, yielding \(D_\nu\eta=0\). Thus, varying \(\nu\) changes
\(\widehat\Theta
=\left.\varphi(\nu)\right|_{t,\Theta,\eta}\)
while keeping the residual \(\left.h(\widehat\Theta)\right|_{t,\Theta}=\eta\). 

Set
\(\xi:=\operatorname{col}(e,s,e_\Pi,\eta)
\in\mathcal U_\xi\subset\mathbb R^{24}\)
and \(\zeta:=(\nu,\Theta)\in\mathcal K_\zeta\), where
\(\mathcal K_\zeta:=\mathcal K_\nu\times\mathcal K_\Theta\)
and \(\mathcal K_\nu:=\psi(\mathcal S_\Theta)\). Define the forcing term
\(d(t,\zeta):=
\overline E_A(t,0,\nu,\Theta)\dot W_r^\star(t)
+K_\Theta(t,0,\nu,\Theta)[q_\Theta(t,\Theta)]\),
together with
\(d_0:=
\sup_{(t,\zeta)\in T\times\mathcal K_\zeta}
\|\overline E_A(t,0,\nu,\Theta)\|\)
and
\(\overline K_\Theta:=
\sup_{(t,\zeta)\in T\times\mathcal K_\zeta}
\|K_\Theta(t,0,\nu,\Theta)\|\). For rate bounds \(\|\dot\Theta(t)\|\leq\ell\) and
\(\|\dot W_r^\star(t)\|\leq\ell_w\) where constants \(\ell,\ell_w\geq0\), let
\(\overline d_{\ell,\ell_w}:=
d_0\ell_w+\overline K_\Theta\ell\).

\begin{prop}[System equilibrium tube]
\label{prop:transverse_coordinate_representation}
Suppose that \(W_r^\star\) is continuously differentiable,
\(\widehat A(\widehat\Theta)\) has full row rank, and
\(\operatorname{rank}
D_{\widehat\Theta}h(t,\widehat\Theta,\Theta)=6\)\,\(\forall(t,\widehat\Theta,\Theta)\in
T\times\mathcal U_{\widehat\Theta}\times\mathcal U_\Theta\), and
\(\dot{\widehat\Theta}
=-\mathcal G(\widehat\Theta,W_r)^*z\).
Then the following statements hold.
\begin{enumerate}
\item
Locally around every point satisfying
\(h(t,\widehat\Theta,\Theta)=0\), there exists a smooth map
\(\psi\) such that
\eqref{eq:time_varying_coordinate_transformation}
is a local diffeomorphism, with inverse
\(\widehat\Theta=\varphi(t,\eta,\nu,\Theta)\).

\item
In transformed coordinates, the closed-loop system combining \eqref{eq:closed_plant_dynamics}, \eqref{eq:filter} and
\eqref{adaptivelawComplete} takes the form
\begin{equation}
\begin{aligned}
\dot e
&=
\mathcal J\bigl(\exp(e^\wedge)\bigr)(s-K_e e),
\\
I\dot s
&=
-I\nabla_s s
-I\nabla_{V_d^b}s
+I\nabla_{K_e e}s
-K_s s-\overline\rho,
\\
\dot e_\Pi
&=-L_\Pi e_\Pi+\overline\rho,
\\
\dot\eta
&=
\overline E_A(t,\eta,\nu,\Theta)\dot W_r^\star(t)
-K_Nz+K_\Theta[q_\Theta(t,\Theta)],
\\
\dot\nu
&=-N_Tz,
\\
\dot\Theta
&=q_\Theta(t,\Theta).
\end{aligned}
\label{eq:transformed_adaptive_closed_loop}
\end{equation}

\item
Suppose that \(\zeta(t)\in\mathcal K_\zeta\, \forall t\in T\), \(d_0,\overline K_\Theta<\infty\), and there exists a continuously differentiable function
\(\mathcal V_\perp:
T\times\mathcal U_\xi\times\mathcal K_\zeta
\to\mathbb R_{\geq0}\)
satisfying
\(c_1\|\xi\|^2
\leq\mathcal V_\perp(t,\xi,\zeta)
\leq c_2\|\xi\|^2\)
and
\(\dot{\mathcal V}_\perp
\leq-\alpha\mathcal V_\perp+\beta\|d(t,\zeta)\|^2\)
along \eqref{eq:transformed_adaptive_closed_loop}
whenever \(\mathcal V_\perp\leq\overline V\), for constants
\(c_1,c_2,\alpha,\beta,\overline V>0\) satisfying
\(R_{\ell,\ell_w}:=
(\beta/\alpha)\overline d_{\ell,\ell_w}^{\,2}<\overline V\). Then the tube
$\mathcal T_{\ell,\ell_w}(t)
:=
\left\{
(\xi,\zeta)\in\mathcal U_\xi\times\mathcal K_\zeta:
\mathcal V_\perp(t,\xi,\zeta)\leq R_{\ell,\ell_w}
\right\}$ is locally forward invariant under trajectories of \eqref{eq:transformed_adaptive_closed_loop}.
Every trajectory contained in this tube satisfies
\begin{equation}
\|\xi(t)\|
\leq
\sqrt{\frac{\beta}{\alpha c_1}}\,
\overline d_{\ell,\ell_w}.
\label{eq:forward_invariant_tube_radius}
\end{equation}
\end{enumerate}
\end{prop}

\begin{proof}
See Section~\ref{PropTube}.
\end{proof}

\subsection{Stability of the closed-loop system}
Since Lemma~\ref{lem:projection_preserves_surjectivity} ensures
that the adaptive law preserves
\(\mathcal S_\Theta=A^{-1}(\mathcal S_A)\),
and we let \(\psi\) be defined on this invariant set, the coordinate \(\nu=\psi(\widehat\Theta)\) therefore remains
in \(\mathcal K_\nu=\psi(\mathcal S_\Theta)\).
Together with the assumed forward invariance of
\(\mathcal K_\Theta\) under the true parameter dynamics $q_\Theta$ in~\eqref{eq:plant_dynamics},
\(\zeta(t)\) necessarily remains in
\(\mathcal K_\zeta=\mathcal K_\nu\times\mathcal K_\Theta\). Under this condition \(\zeta(t)\in\mathcal K_\zeta\, \forall t\in T\), we use this representation \eqref{eq:transformed_adaptive_closed_loop}, to study the convergence of the remaining coordinates, i.e. the transverse error $\xi=\operatorname{col}(e,s,e_\Pi,\eta)$, through a Lyapunov analysis. Theorem~\ref{thm:robust_tube_stability} establishes local uniform exponential stability of $\mathcal T_{\ell,\ell_w}$ under the stated assumptions and quantifies the resulting ultimate error bound. For a constant desired pose and constant unknown allocation, the tube reduces to the zero-error manifold, \textcolor{black}{and the tracking, momentum, and wrench-residual errors converge exponentially to zero}.
\begin{theorem}[Local uniform exponential stability of the equilibrium tube $\mathcal T_{\ell,\ell_w}$]
\label{thm:robust_tube_stability}
Consider the closed-loop dynamics \eqref{eq:transformed_adaptive_closed_loop}, on the neighborhood \(
\mathcal U_\xi\times\mathcal K_\zeta
\) around the tube $\mathcal T_{\ell,\ell_w}$, written in $\xi=(x,\eta)$ coordinates
\begin{equation}
\begin{aligned}
\dot x
&=
f_x(t,x,\zeta)
+B_\rho\bigl(\eta+r_\rho(t,x,\eta,\zeta)\bigr),
\\
\dot\eta
&=
-K_N(t,\eta,\zeta) z
+d(t,\zeta)
+\delta_\eta(t,\eta,\zeta),
\end{aligned}
\label{eq:exact_transverse_tube_dynamics}
\end{equation}
where
\(
\delta_\eta(t,0,\zeta)=0,
\;
r_\rho(t,0,\eta,\zeta)=0.
\)

Then, on this neighborhood, there exists a positive-definite Lyapunov function 
$c_1\|\xi\|^2
\leq
\mathcal V_\perp(\xi)
\leq
c_2\|\xi\|^2$, with respect to which the tube $\mathcal T_{\ell,\ell_w}(t)$ is locally exponentially stable, uniformly over
\(\zeta\in\mathcal K_\zeta\), for the closed-loop system  in \eqref{eq:exact_transverse_tube_dynamics}. Specifically, there exist
constants \(r>0\), \(c\geq1\), and \(\lambda>0\), independent of the
initial time \(t_0\) and uniform over
\(\zeta\in\mathcal K_\zeta\), such that every solution initialized within
distance \(r\) from the tube satisfies, for all $t\geq t_0$
\[\resizebox{\columnwidth}{!}{$\displaystyle
\operatorname{dist}\!\left(
(\xi(t),\zeta(t)),\mathcal T_{\ell,\ell_w}(t)
\right)
\leq
c e^{-\lambda(t-t_0)}
\operatorname{dist}\!\left(
(\xi(t_0),\zeta(t_0)),\mathcal T_{\ell,\ell_w}(t_0)
\right)
$}\]
Thus, trajectories starting sufficiently close to the tube remain close
to it and converge to it exponentially, rendering \(\limsup_{t\to\infty}\|\xi(t)\|
\leq \sqrt{\frac{R_{\ell,\ell_w}}{c_1}}\). If, in addition, \(
d(t,\zeta)\equiv0,
\) i.e. constant desired pose $g_d$ and constant unknown parameters $\Theta$, then the tube collapses to the zero-error manifold
\[
\mathcal T_{0,0}
=
\left\{
(\xi,\zeta)\in\mathcal U_\xi\times\mathcal K_\zeta:
\xi=0
\right\}\subset \mathcal T_{\ell,\ell_w}.
\]
which is locally uniformly exponentially stable, and $\xi(t)$ satisfies
\(
\|\xi(t)\|
\leq
c e^{-\lambda(t-t_0)}
\|\xi(t_0)\|
\), making all pose tracking and wrench-residual errors converge exponentially to zero.
\end{theorem}
\begin{proof}
     See Section~\ref{StabilityTheorem}.
\end{proof}

\section{Experimental Validation}
\label{sec:experimental-validation}
Three free-flight experiments were conducted to evaluate the proposed framework: $75^\circ$ roll (Exp.~1), simultaneous $30^\circ$ roll-pitch-yaw motion (Exp.~2), and translation at this inclined attitude (Exp.~3). Two vehicle/model configurations, distinct adaptation tunings, and different injected geometric and aerodynamic \textcolor{black}{perturbations introduce} diverse operating conditions. Each experiment shares the initial map estimate $\widehat A_0$, which is obtained from the perturbations, and outer-loop gains; the baseline, where the adaptation is turned off, retains $\widehat A_0$. The videos of the experiments are available on \url{https://youtube.com/playlist?list=PLc-1K9_r3na8&si=W_bu9ktTnoAW1bP4}.

\begin{figure}[t]
\centering\includegraphics[width=\columnwidth]{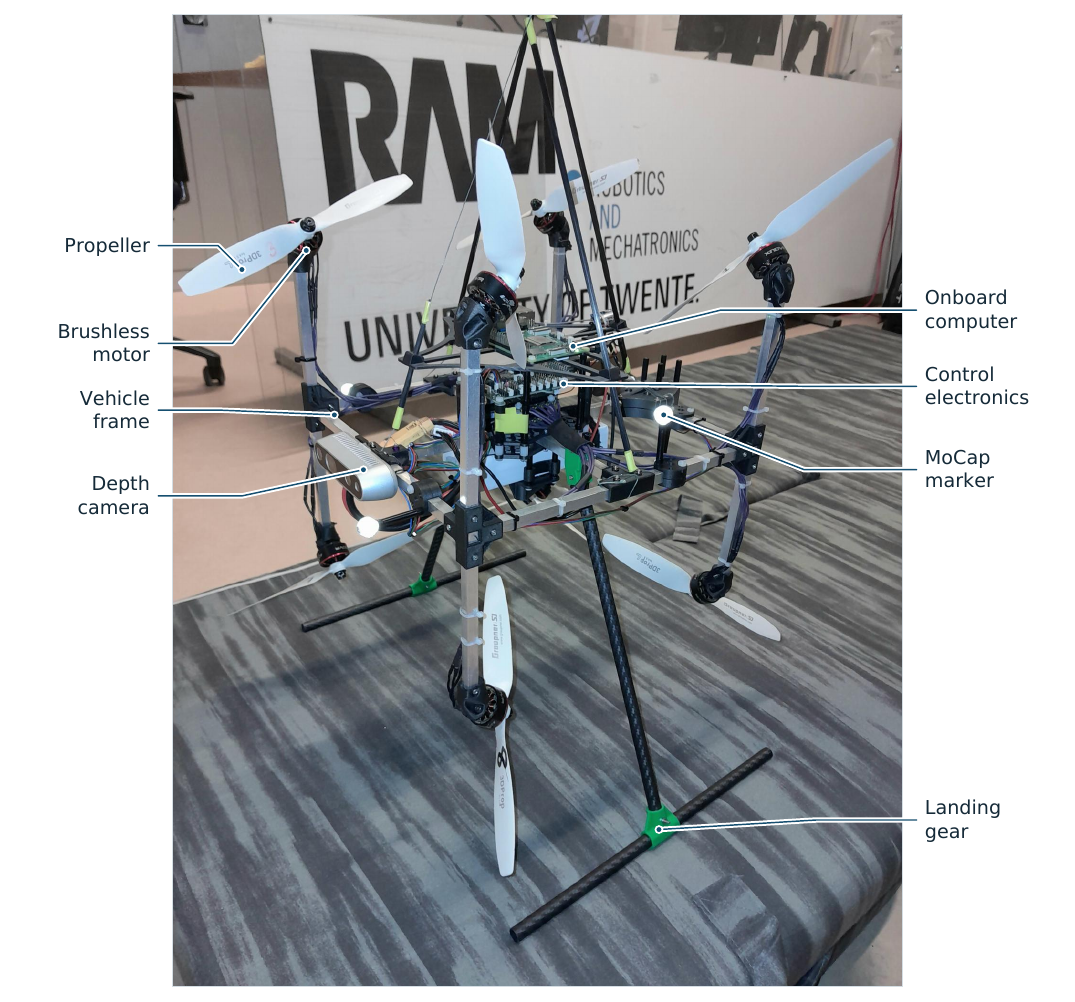}
\caption{Omnirotor platform used in the experimental campaign and its principal components.}
\label{fig:validation-vehicle}
\end{figure}

\begin{figure*}[!t]
\centering\includegraphics[width=1\linewidth]{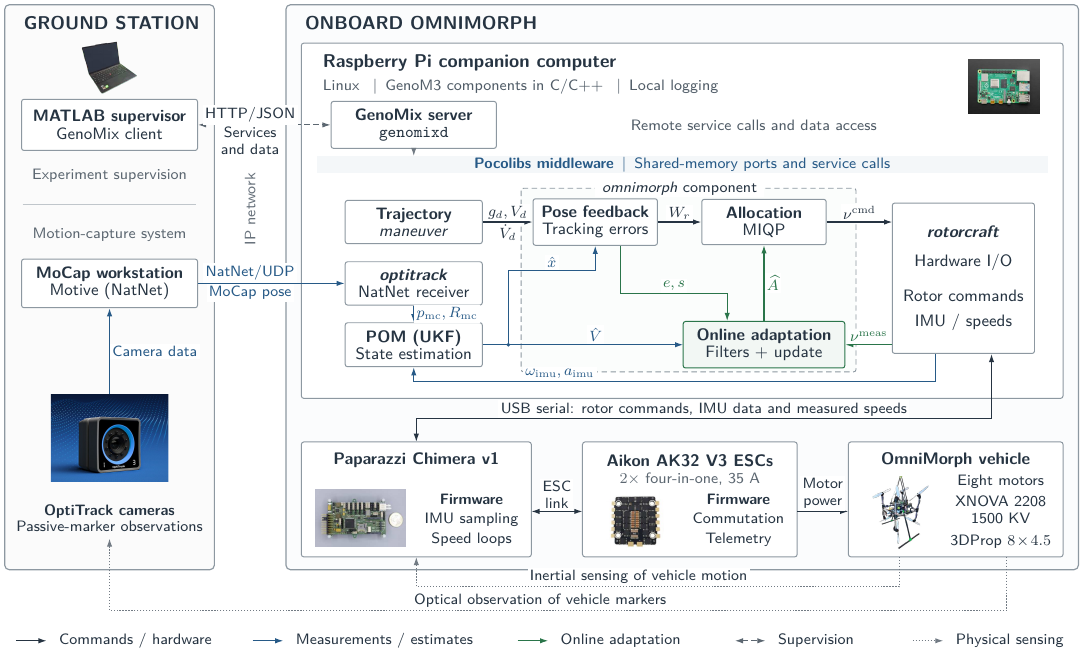}
\caption{Experimental hardware and software architecture, showing
ground-station supervision, onboard computation, and the sensing and
actuation interfaces. The POM software implements a UKF estimator fusing motion-capture pose and IMU measurements to provide state feedback to the pose controller. Filtered motion and tracking-error signals, together with measured rotor speeds, drive online adaptation of the allocation map used by the MIQP allocator.}
\label{fig:validation-architecture}
\end{figure*}

\paragraph{Platform and sensing}
The eight-propeller vehicle in Fig.~\ref{fig:validation-vehicle} uses a Paparazzi Chimera~v1 flight controller, a Raspberry~Pi on-board computer, XNOVA Lightning V2N~2208 1500~KV brushless DC motors to drive the propellers, Graupner 3DProp $8\!\times\!4.5$ bidirectional propellers, and Aikon AK32~V3 35~A 2-6S ESCs regulating the DC motors' speeds. The open-source GenoM3 software, written in C++, embeds the controller, adaptation, and state estimation code on the on-board computer. Figure~\ref{fig:validation-architecture} \textcolor{black}{shows how} the standard GenoM3 functions are used in the experiments: \textit{optitrack}, which supplies motion-capture pose, \textit{rotorcraft}, handling motor commands, speed telemetry and IMU data, \textcolor{black}{and} \textit{maneuver} initializes, supervises and replays reference motion using minimum-time trajectories with piecewise-constant snap, subject to prescribed velocity, acceleration, jerk, and snap limits. These \textcolor{black}{linear/angular speed} and acceleration limits are, respectively, $1$~m/s, $1$~m/s$^2$, $1$~rad/s, and $1$~rad/s$^2$. 

\textit{POM}, running \textcolor{black}{with a period of} $1$~ms with a $0.3$~s history, performs state estimation and sensor fusion. Its Unscented Kalman Filter estimates position, attitude, linear and angular velocities by fusing the motion capture data from \textit{optitrack} and the IMU data fed from \textcolor{black}{the} \textit{rotorcraft} component, with a 15-dimensional error covariance, constant-acceleration/angular-velocity prediction. Acceleration/angular-velocity process-noise standard deviations are $200\Delta t/3$~m/s$^2$ and $50\Delta t/3$~rad/s. IMU and speed telemetry run at $1000$ and $500$~Hz while the gyroscope/accelerometer low-pass filter cutoffs are $20/5$~Hz.

Table~\ref{tab:validation-tuning} gives the nominal model and tuning values. The  position-integral acceleration gains \textcolor{black}{are} $(4,4,6)$~s$^{-3}$. To prevent the wind-up, the position, velocity and position-integral saturation limits are set to $0.2$~m, $2$~m/s and $0.1$~m\,s per component.

For $u_i=\nu_i|\nu_i|$, with signed speed $\nu_i$ in hertz, control allocation uses the Mixed-Integer Quadratic Program (MIQP) scheme proposed here \cite{MIQP}, which solves this constrained optimization at every $1$~ms control period
\begin{equation}
\begin{aligned}
\min_{u\in\mathbb R^8,\,y\in\{0,1\}^8}\quad
 &10\|u-u^-\|^2+5\!\times\!10^4\!\sum_i|y_i-y_i^-|\\
\text{s.t.}\quad Bu=a_c,&\;-\bar u+(\bar u+\underline u)y_i\leq u_i,\;
u_i\leq-\underline u+(\bar u+\underline u)y_i,
\end{aligned}
\label{eq:validation-miqp}
\end{equation}
where $\underline u=\nu_{\min}^2$, $\bar u=\nu_{\max}^2$, and $u^-,y^-$ are the preceding decisions. $B=\operatorname{diag}(m^{-1}I_3,J^{-1})\operatorname{diag}(R,I_3)\widehat G$, with $\widehat G$ the force-first form of $\widehat A$, and $a_c$ includes the desired wrench to be allocated. This preserves the practical speed deadband and limits imposed by the ESCs.

\begin{table}[!t]
\caption{Vehicle parameters and controller/adaptation tuning}
\label{tab:validation-tuning}
\centering\footnotesize
\setlength{\tabcolsep}{3pt}\renewcommand{\arraystretch}{1.03}
\begin{tabularx}{\columnwidth}{@{}Xcc@{}}
\toprule
Parameter & Exp.~1 & Exps.~2-3\\
\midrule
$m$ (kg) & 1.654 & 1.575\\
$J$ (kg m$^2$) & \multicolumn{2}{c}{$0.0113I_3$}\\
$L_n$ (m), $\vartheta_n$ & \multicolumn{2}{c}{$0.2165/\sqrt3$, $50^\circ$}\\
$c_{f,n}$ (N Hz$^{-2}$) & $1.9586\!\times\!10^{-4}$ & $1.5\!\times\!10^{-4}$\\
$c_{\tau,n}$ (N m Hz$^{-2}$) & $2.822\!\times\!10^{-6}$ & $2.2\!\times\!10^{-6}$\\
$|\nu|$ bounds (Hz) & $[30,225]$ & $[34,220]$\\
\midrule
$K_e$: rotation / $xy$ / $z$ & \multicolumn{2}{c}{3.94449 / 1.47920 / 1.33975}\\
$K_s$: rotation & 0.859427 & 0.859427\\
$K_s$: translation $xy$ / $z$ & 22.3634 / 30.8641 & 21.2953 / 29.3899\\
\midrule
$\alpha$ & 8 & 0.9\\
$L_\Pi$ / $P_\Pi$ & $80I_6$ / $0.125I_6$ & $400I_6$ / $0.00125I_6$\\
$Q_\Pi$ / $H$ & $20I_6$ / $50I_6$ & $I_6$ / $20I_6$\\
Adaptation-surface $K_e^a$ & $30I_6$ & $10I_6$\\
$\gamma_m$ / $\gamma_\beta$ & $10^3$ / $10^3$ & 40 / 250\\
$\gamma_f$ / $\gamma_\tau$ & $5\!\times\!10^5$ / $10^5$ & $5\!\times\!10^4$ / $5\!\times\!10^5$\\
Input / z-signal cutoff (Hz) & 8 / 8 & 15 / 20\\
\bottomrule
\end{tabularx}
\vspace{2pt}
\parbox{\columnwidth}{\scriptsize Gain entries denote diagonal values. $K_e$ has units s$^{-1}$ and $K_s$ has rotational/translational units kg m$^2$/s and kg/s. $K_e^a$ belongs to the adaptation surface $s$.}
\end{table}

\begin{table}[!t]
\centering
\caption{Signed initial parameter deviations $\delta_{q,i}$ (\%)}
\label{tab:validation-uncertainty}
\footnotesize
\setlength{\tabcolsep}{3pt}
\begin{tabular}{@{}crrrrrrrr@{}}
\toprule
& \multicolumn{4}{c}{Exp.~1} & \multicolumn{4}{c}{Exps.~2--3}\\
\cmidrule(lr){2-5}\cmidrule(l){6-9}
Rotor & $L$ & $c_f$ & $c_\tau$ & $\vartheta$
      & $L$ & $c_f$ & $c_\tau$ & $\vartheta$\\
\midrule
1 & +38.3 & +44.4 & +30.0 & -36.0 & +42.6 & -54.7 & -44.0 & +50.9\\
2 & +32.9 & +31.8 & -33.7 & +36.9 & +50.3 & -40.4 & +47.6 & +59.4\\
3 & +37.9 & +40.8 & -38.4 & +43.7 & -47.9 & +47.0 & +56.8 & +48.9\\
4 & -34.1 & -47.6 & +30.5 & -43.4 & -53.1 & +46.4 & -52.8 & +42.9\\
5 & -38.3 & -41.2 & -32.8 & +34.0 & +45.7 & -55.6 & +52.1 & -40.0\\
6 & -46.0 & -49.4 & -36.3 & -43.8 & +44.4 & +58.8 & +42.8 & -55.2\\
7 & +47.5 & -47.9 & +31.7 & +30.8 & -53.1 & -40.5 & +50.6 & +45.9\\
8 & -33.4 & -47.6 & +32.0 & -38.4 & +57.8 & -41.6 & -42.1 & +42.0\\
\bottomrule
\end{tabular}

\vspace{2pt}
\parbox{\linewidth}{\scriptsize
Parameter deviations relative to the corresponding nominal values in
Table~\ref{tab:validation-tuning}. Each pair of experiments with and
without adaptation starts from an identical parameter initialization.}
\end{table}

\begin{figure}[!t]
\centering
\includegraphics[width=1\columnwidth]{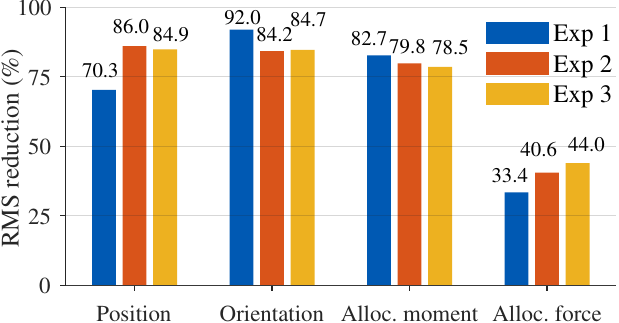}
\caption{RMS reductions relative to the fixed-map (adaptation off)
baseline, showing that the proposed method achieves consistent favorable
performance across different initializations, trajectories, and tunings.}
\label{fig:validation-rms}
\end{figure}
\begin{figure}[!t]
    \centering
    \includegraphics[width=1\columnwidth]{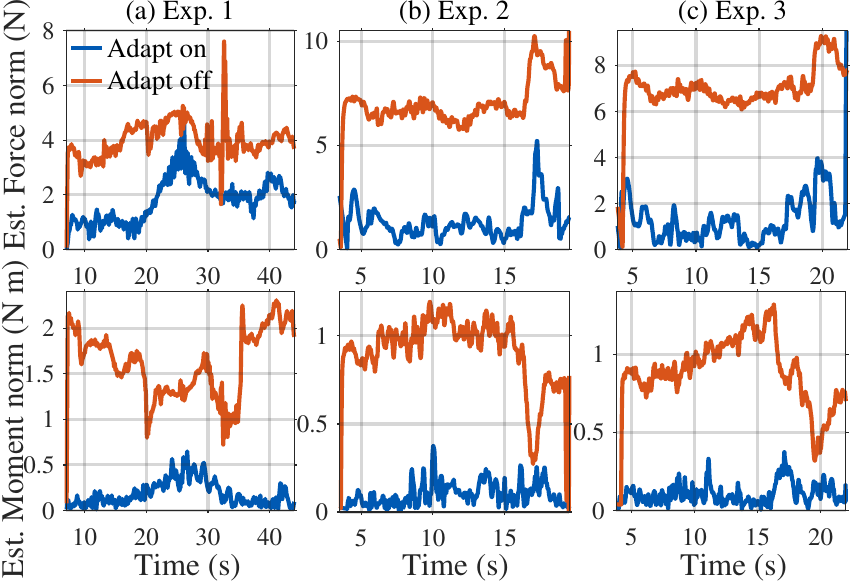}
   \caption{Estimated residual force (top) and moment (bottom) norms in
(a)~Experiment~1, (b)~Experiment~2, and (c)~Experiment~3,
with adaptation enabled (blue) and disabled (orange).
During the motion, relative to adaptation disabled,
the force and moment RMS values decrease by approximately
\(51.0\%\) and \(86.2\%\) in Experiment~1,
\(78.3\%\) and \(87.0\%\) in Experiment~2,
and \(75.0\%\) and \(86.4\%\) in Experiment~3, respectively.}
    \label{fig:phyint}
\end{figure}
\begin{figure*}[t]
\centering\includegraphics[width=1\textwidth]{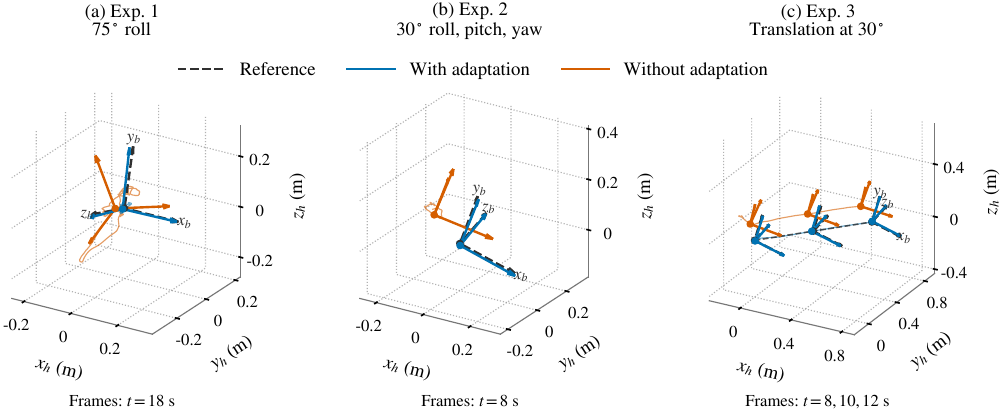}
\caption{Snapshots of frames during pose tracking with adaptation (blue) and without adaptation (orange): (a) a $75^\circ$ roll maneuver; (b) a simultaneous $30^\circ$ roll, pitch, and yaw maneuver; and (c) translation while maintaining the same attitude target. Frame origins represent vehicle positions, and frame axes represent attitudes at the indicated maneuver times. Thin curves trace the position trajectories from hover until the indicated times. Dashed black lines show the corresponding reference trajectory. Poses are expressed relative to each experiment's initial hover reference pose $(x_h,y_h,z_h)$.}
\label{fig:frameMotion}
\end{figure*}

\begin{figure*}[!t]
\centering\includegraphics[width=1\textwidth]{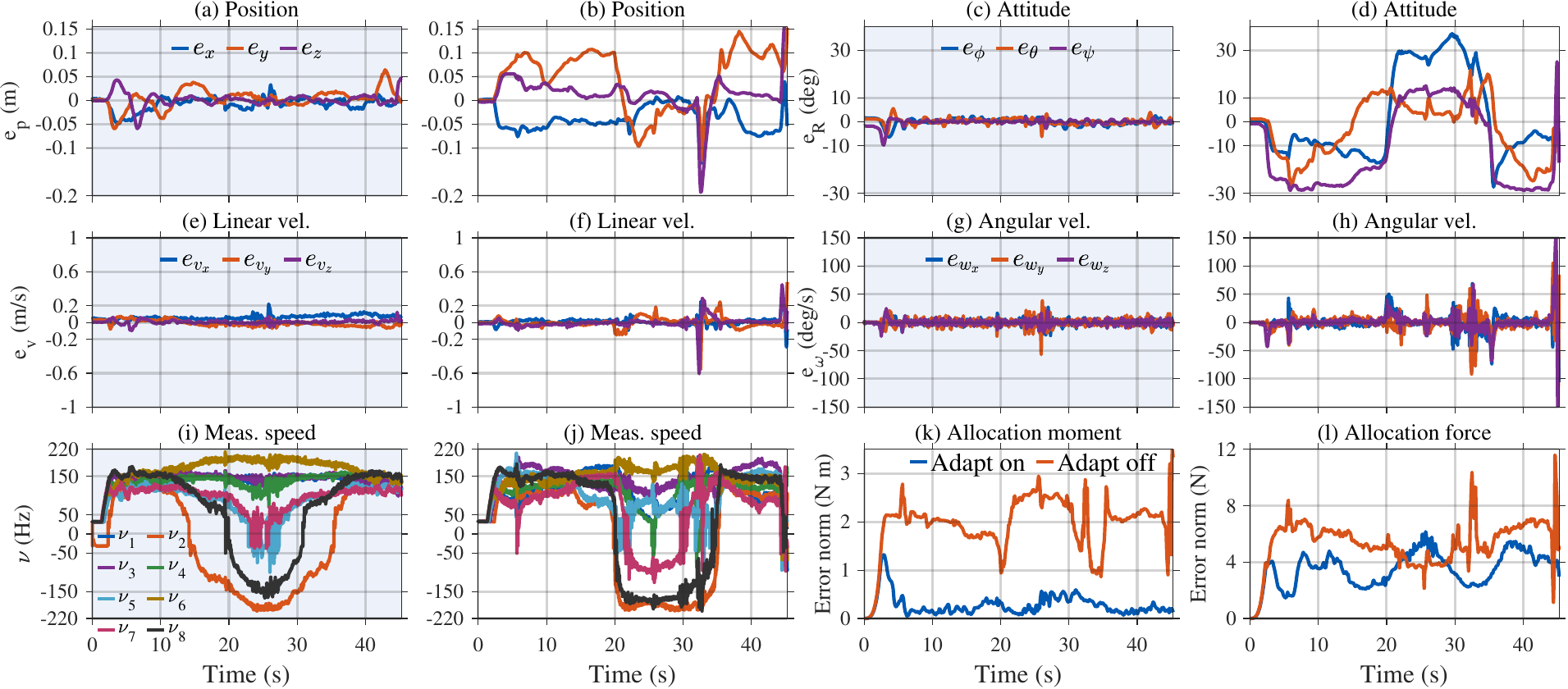}
\caption{Exp.~1: tracking and allocation performance during the $75^\circ$ roll maneuver. Shaded panels show the adaptive case whereas the adjacent panels show the baseline using the same geometric controller with the allocation map fixed and adaptation turned off. Online adaptation suppresses the large persistent attitude errors and reduces position deviations observed with the fixed-map baseline, while maintaining good tracking through rotor-speed reversals. The final two panels show a pronounced reduction in the nominal-model moment discrepancy with a generally lower force discrepancy.}
\label{fig:validation-exp1}
\end{figure*}

\begin{figure*}[!t]
\centering\includegraphics[width=\textwidth]{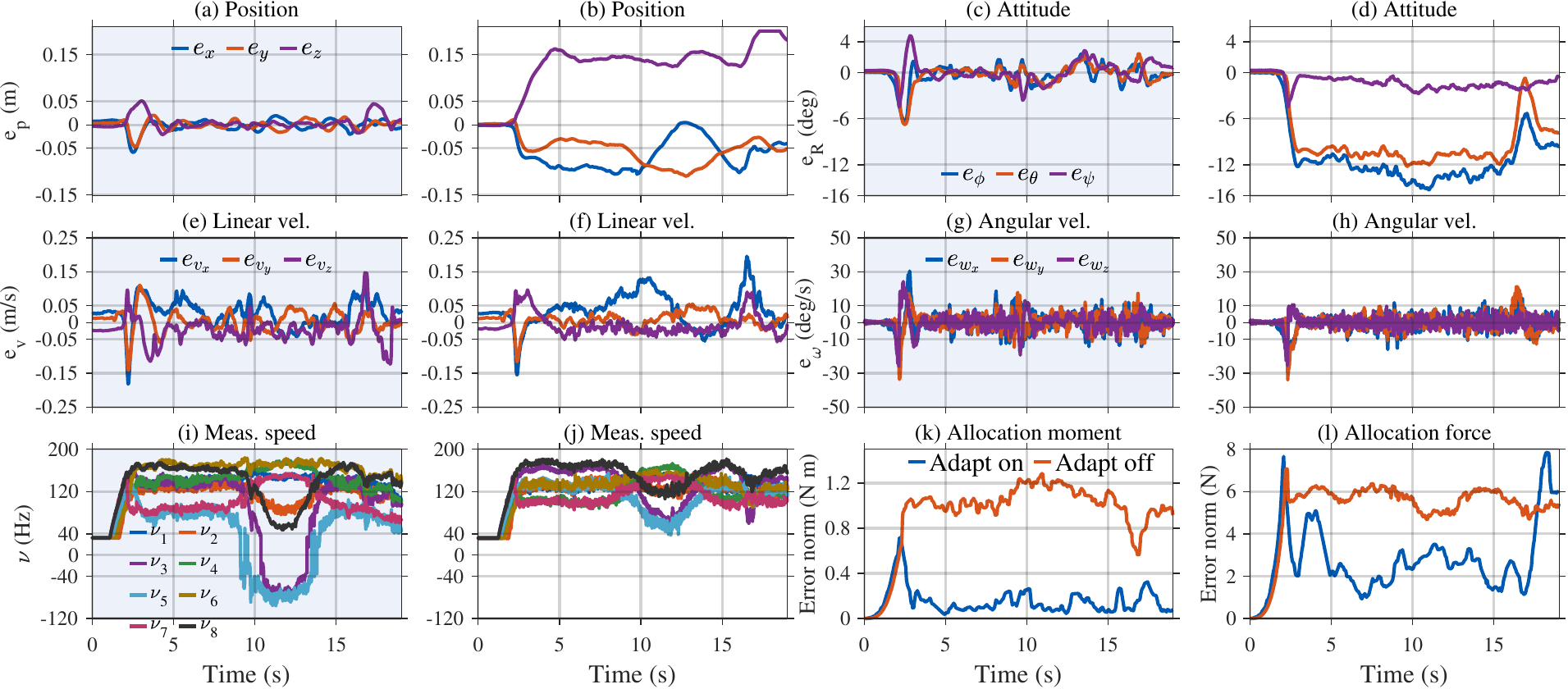}
\caption{Exp.~2: simultaneous $30^\circ$ roll-pitch-yaw maneuver with more aggressive attitude transitions (4~s versus 8~s in Exp.~1) and larger allocation perturbations. Despite these increased demands, our method reduces the peak position and attitude error norms by approximately $62\%$ and $51\%$, respectively, and their RMS values by $86.0\%$ and $84.2\%$. The allocation moment and force RMS discrepancies decrease by $79.8\%$ and $40.6\%$, respectively. \textcolor{black}{The plot arrangement} and shading are the same as Fig.~\ref{fig:validation-exp1}.}
\label{fig:validation-exp2}
\end{figure*}

\begin{figure*}[!t]
\centering\includegraphics[width=\textwidth]{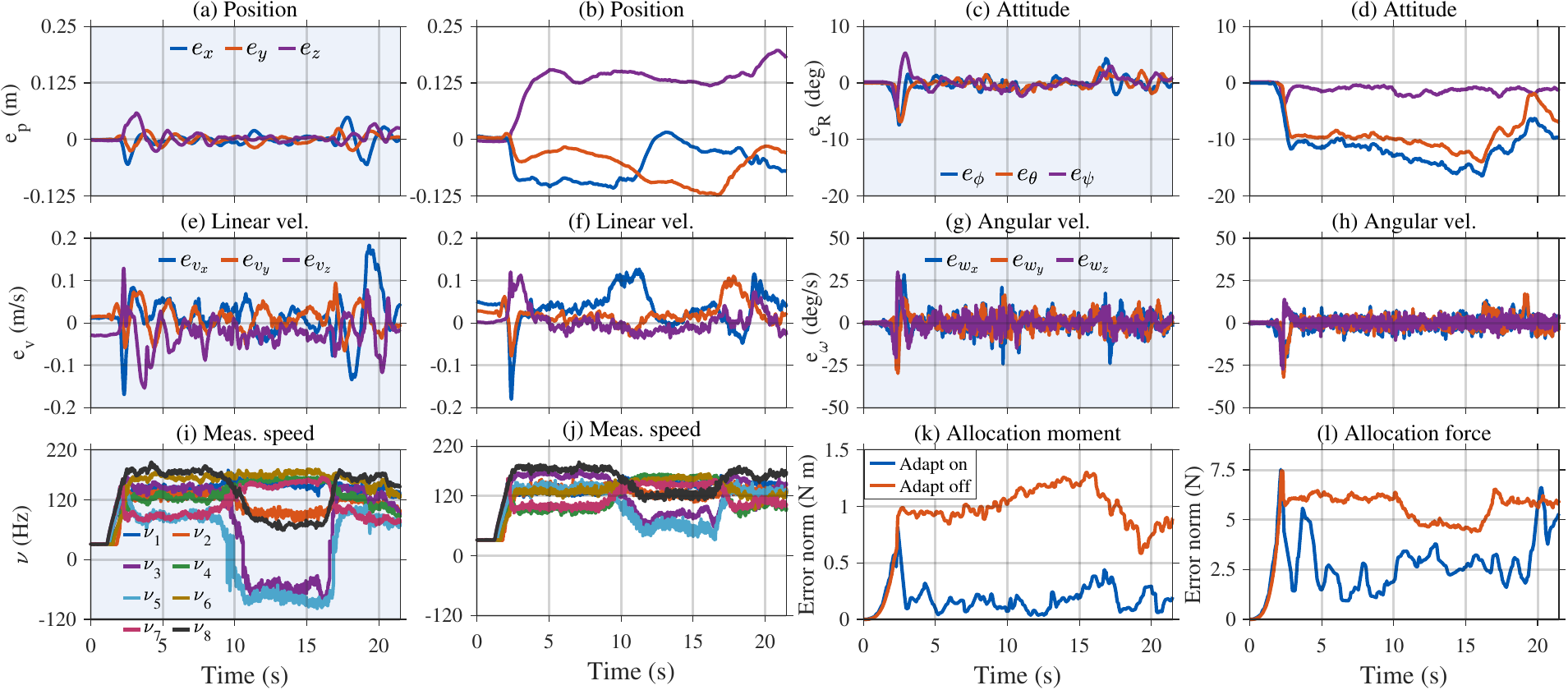}
\caption{Exp.~3: a $0.85$~m translation over 4~s while maintaining
$30^\circ$ roll, pitch, and yaw, testing coupled position and attitude
tracking scenario under the same perturbations as Exp.~2. Adaptation keeps the position and attitude error norms peaks below $1.7$~cm and $1.9^\circ$, compared with \textcolor{black}{baseline values of} $17.3$~cm and $21.4^\circ$, respectively, while their RMS values decrease by $84.9\%$ and $84.7\%$. The allocation moment and force RMS discrepancies decrease by $78.5\%$ and $44\%$, respectively. Panel arrangement and
shading follow Fig.~\ref{fig:validation-exp1}.}
\label{fig:validation-exp3}
\end{figure*}

\paragraph{Adaptation and initialization}
The update uses measured speeds by the ESCs DShot telemetry protocol and the composite signal $z=-s+\alpha P_\Pi e_\Pi-H^\top e$ whose gains are displayed in Table~\ref{tab:validation-tuning}. \textcolor{black}{The midpoint integration method is used to obtain the allocation estimate in discrete time}, which uses at most a $1$~ms step, while the momentum filter dynamics is integrated exactly using a held-input update. Input/$z$ filters have orders $1/1$ in Exp.~1 and $2/2$ in Exps.~2-3, initialized from the first sample. The latter use cascaded poles $\lambda=2\pi f_c/\sqrt{2^{1/n}-1}$ for overall cutoff $f_c$. Projection bounds the singular values relative to $\widehat A_0$, with lower factor $10^{-3}$ and upper factors $2.5$ and $3$, respectively in Exp.~1 and Exps.~2-3.

For $q\in\{L,c_f,c_\tau,\vartheta\}$, Table~\ref{tab:validation-uncertainty} reports the perturbation percentage
\(
 \delta_{q,i}=100\frac{\widehat q_i(0)-q_{n,i}}{q_{n,i}}\;[\%]
\) in each parameter.
Here $r_i=L_i\sigma_i$, $\sigma_i\in\{-1,1\}^3$, and $\vartheta$ is rotor tilt; radial distance from the center of the vehicle is $\sqrt3 L_i$. $|\delta_{q,i}|$ is the injected mismatch magnitude. The deviations span $30$-$50\%$ in Exp.~1 whereas in Exps.~2-3 they are increased to \textcolor{black}{cover the range} $40$-$60\%$, simultaneously perturbing both actuator geometry and aerodynamic coefficients randomly for each rotor. 

\paragraph{Error measures}
Attitude error is $e_R:=\tfrac12(R_d^\top R-R^\top R_d)^\vee=\operatorname{col}(e_\phi,e_\theta,e_\psi)$, plotted after multiplication by $180/\pi$, whereas $e_p:=p_b-p_d$. The allocation error diagnostic is chosen to be relative to the nominal map, since the exact true allocation is unknown. \textcolor{black}{It is} the input-weighted nominal-model discrepancy $\rho_n=(\widehat A-A_n)u^{\rm cmd}$, with moment/force norms given by $\|\rho_{n,1:3}\|$ and $\|\rho_{n,4:6}\|$. Figure~\ref{fig:validation-rms} uses $\mathrm{RMS}=\sqrt{T^{-1}\int_\mathcal T\|e(t)\|^2dt}$, and reduction is $100(1-\mathrm{RMS}_{\rm adaptive \;on}/\mathrm{RMS}_{\rm adaptive \;off})$, whereas Fig. \ref{fig:phyint} compares the residual force and moment norms estimated using the acceleration- and momentum-based residual wrench observer described in~\cite{VeenstraEtAl2026}, illustrating
the considerable reduction in the estimated  wrench achieved with adaptation enabled.

Figure~\ref{fig:frameMotion} shows \textcolor{black}{the trajectory} tracking performance at different instants after hovering in the 3D space during the experiments. It demonstrates the effectiveness of our scheme in all tested scenarios compared to the baseline standard geometric controller with pose integral action, having the adaptation off and the same perturbed initial allocation. The results are detailed in Sec. VI.A-C.

\subsection[Exp. 1: Large-Attitude Single-Axis Maneuver]{Exp. 1: Large-Attitude Single-Axis Maneuver}
With zero pitch/yaw, at times $3$, $10.5$, $18$, $25.5$ and $33$~s, the commanded \textcolor{black}{roll waypoints} are\textcolor{black}{, respectively,} $0^\circ$, $30^\circ$, $75^\circ$, $30^\circ$ and $0^\circ$ with hovering position kept constant at $p_d=(0,0,1.2)$~m. Figure~\ref{fig:validation-exp1} shows the significant decrease in attitude tracking errors and moment-map discrepancy during the experiment, with improved position regulation despite rotor reversals. The reduction in RMS, reported in Fig.~\ref{fig:validation-rms}, supports this observation. 

\subsection[Exp. 2: Three-Axis Attitude Maneuver]{Exp. 2: Fast three-Axis Attitude Maneuver}
The common trajectory takes off to $1$~m relative height by $3$~s, holds until $4$~s, reaches $30^\circ$ roll, pitch and yaw at $8$~s, returns upright at $12$~s and lands at $15$~s. Despite larger initialization errors, stemming from larger allocation perturbation errors (Table \ref{tab:validation-uncertainty}), and different filters, Fig.~\ref{fig:validation-exp2} illustrates that position and attitude RMS decrease by $86.0\%$ and $84.2\%$, respectively, demonstrating \textcolor{black}{the ability to achieve superior performance with a different set of adaptation gains and a faster, more complex attitude reference trajectory}.  

\subsection[Exp. 3: Translation at an Inclined Attitude]{Exp. 3: Translation at an Inclined Attitude}
Using the same adaptive gains as Exp.~2, the reference trajectory
reaches a relative height of $0.9$~m at $3$~s, holds until $4$~s,
and attains the commanded $30^\circ$ roll, pitch, and yaw at $8$~s.
It then commands a $0.849$~m horizontal translation over 4~s to
$(0.6,0.6,0.9)$~m, expressed relative to the initial position,
while maintaining the inclined attitude.
Figure~\ref{fig:validation-exp3} demonstrates improved tracking
during this coupled motion. During the motion,
adaptation reduces the position and attitude RMS errors by
$84.9\%$ and $84.7\%$, respectively, and the allocation moment
and force RMS discrepancies by $78.5\%$ and $44.0\%$, respectively. Consistent tracking and nominal-map improvements across the three conditions demonstrate the practical advantage under substantial allocation map uncertainty.

\section{Conclusion}
This work presented an intrinsic adaptive-allocation framework for fully actuated multirotors, integrating online allocation updates with geometric pose tracking on \(\SE(3)\). The proposed product Riemannian metric incorporates the geometry of the rotor parameters and the positivity of the aerodynamic coefficients, while a barrier projection maintains prescribed singular-value bounds and preserves the estimated allocation map's surjectivity. Under the stated assumptions and gain conditions, the Lyapunov analysis establishes local uniform exponential stability of a forward-invariant error tube whose size depends on the rates of variation of the true allocation parameters and the equilibrium reference wrench. For a constant desired pose and constant true allocation, the tube collapses to the zero-error manifold, yielding exponential convergence of the tracking, momentum, and wrench-residual errors.

Three flight experiments demonstrated improved performance during large-angle attitude maneuvers and translation at an inclined attitude, with randomized initial rotor geometric and aerodynamic parameter mismatches of \(30\%\)-\(60\%\). Compared with a fixed-map geometric controller with integral action, adaptation reduced position and attitude RMS errors by up to \(86\%\) and \(92.0\%\), respectively. The nominal-model allocation moment and force RMS discrepancies decreased by up to \(82.7\%\) and \(44\%\), respectively, while the RMS values of the estimated residual force and moment also decreased by up to \(78.3\%\) and \(87.2\%\), respectively, compared with the fixed-map baseline. These improvements were obtained across different adaptation tunings and reference trajectories while respecting the implemented rotor-speed constraints. Future directions include incorporating these actuator constraints explicitly into the stability analysis, extending the framework to underactuated vehicles, and evaluating the framework during physical interaction and on morphing platforms.

\bibliographystyle{IEEEtran}
\bibliography{Bibliography}

\begin{thebibliography}{10}
\providecommand{\url}[1]{#1}
\csname url@rmstyle\endcsname
\providecommand{\newblock}{\relax}
\providecommand{\bibinfo}[2]{#2}
\providecommand\BIBentrySTDinterwordspacing{\spaceskip=0pt\relax}
\providecommand\BIBentryALTinterwordstretchfactor{4}
\providecommand\BIBentryALTinterwordspacing{\spaceskip=\fontdimen2\font plus
\BIBentryALTinterwordstretchfactor\fontdimen3\font minus
  \fontdimen4\font\relax}
\providecommand\BIBforeignlanguage[2]{{%
\expandafter\ifx\csname l@#1\endcsname\relax
\typeout{** WARNING: IEEEtran.bst: No hyphenation pattern has been}%
\typeout{** loaded for the language `#1'. Using the pattern for}%
\typeout{** the default language instead.}%
\else
\language=\csname l@#1\endcsname
\fi
#2}}

\bibitem{NASCIMENTO2019129}
\BIBentryALTinterwordspacing
T.~P. Nascimento and M.~Saska, ``Position and attitude control of multi-rotor
  aerial vehicles: A survey,'' \emph{Annual Reviews in Control}, vol.~48, pp.
  129--146, 2019. [Online]. Available:
  \url{https://www.sciencedirect.com/science/article/pii/S1367578819300483}
\BIBentrySTDinterwordspacing

\bibitem{RashadEtAl2020}
R.~Rashad, J.~Goerres, R.~Aarts, J.~B.~C. Engelen, and S.~Stramigioli, ``Fully
  actuated multirotor {UAV}s: A literature review,'' \emph{IEEE Robotics \&
  Automation Magazine}, vol.~27, no.~3, pp. 97--107, 2020.

\bibitem{actuationprop}
G.~Michieletto, M.~Ryll, and A.~Franchi, ``Fundamental actuation properties of
  multirotors: Force–moment decoupling and fail–safe robustness,''
  \emph{IEEE Transactions on Robotics}, vol.~34, no.~3, pp. 702--715, 2018.

\bibitem{hong2022geometric}
Y.~Hong, R.~Rashad, S.~Noh, T.~Lee, S.~Stramigioli, and F.~C. Park, ``A
  geometric formulation of multirotor aerial vehicle dynamics,''
  \emph{Nonlinear Dynamics}, vol. 107, no.~1, pp. 495--513, 2022.

\bibitem{franchi2026n5scalinglawtopological}
\BIBentryALTinterwordspacing
A.~Franchi, ``The n-5 scaling law: Topological dimensionality reduction in the
  optimal design of fully-actuated multirotors,'' 2026. [Online]. Available:
  \url{https://arxiv.org/abs/2512.23619}
\BIBentrySTDinterwordspacing

\bibitem{10556890}
B.~Bazzana, R.~Brantjes, C.~Gabellieri, and A.~Franchi, ``An experimentally
  validated model of the propeller force accounting for cross influences on
  multi-rotor aerial systems,'' in \emph{2024 International Conference on
  Unmanned Aircraft Systems (ICUAS)}, 2024, pp. 1163--1169.

\bibitem{DydekEtAl2013}
Z.~T. Dydek, A.~M. Annaswamy, and E.~Lavretsky, ``Adaptive control of quadrotor
  {UAV}s: A design trade study with flight evaluations,'' \emph{IEEE
  Transactions on Control Systems Technology}, vol.~21, no.~4, pp. 1400--1406,
  2013.

\bibitem{SmeurEtAl2016}
E.~J.~J. Smeur, Q.~Chu, and G.~C. H.~E. de~Croon, ``Adaptive incremental
  nonlinear dynamic inversion for attitude control of micro air vehicles,''
  \emph{Journal of Guidance, Control, and Dynamics}, vol.~39, no.~3, pp.
  450--461, 2016.

\bibitem{SpaansEtAl2024}
J.~Spaans, S.~Gilbert, K.~A. Stol, and S.~Al-Zubaidi, ``System identification
  for fully-actuated {UAV} control allocation,'' in \emph{2024 International
  Conference on Unmanned Aircraft Systems}, 2024, pp. 193--200.

\bibitem{VeenstraEtAl2026}
R.~Veenstra, A.~Ali, C.~Gabellieri, and A.~Franchi, ``6d physical interaction
  with an omnidirectional aerial robot,'' \emph{Drones}, vol.~10, no.~2, p.
  129, 2026.

\bibitem{AnnaswamyFradkov2021}
A.~M. Annaswamy and A.~L. Fradkov, ``A historical perspective of adaptive
  control and learning,'' \emph{Annual Reviews in Control}, vol.~52, pp.
  18--41, 2021.

\bibitem{SlotineLi1989}
J.-J.~E. Slotine and W.~Li, ``Composite adaptive control of robot
  manipulators,'' \emph{Automatica}, vol.~25, no.~4, pp. 509--519, 1989.

\bibitem{Lee2013}
T.~Lee, ``Robust adaptive attitude tracking on {SO}(3) with an application to a
  quadrotor {UAV},'' \emph{IEEE Transactions on Control Systems Technology},
  vol.~21, no.~5, pp. 1924--1930, 2013.

\bibitem{GoodarziEtAl2015}
F.~A. Goodarzi, D.~Lee, and T.~Lee, ``Geometric adaptive tracking control of a
  quadrotor unmanned aerial vehicle on {SE}(3) for agile maneuvers,''
  \emph{Journal of Dynamic Systems, Measurement, and Control}, vol. 137, no.~9,
  p. 091007, 2015.

\bibitem{BishebanLee2021}
M.~Bisheban and T.~Lee, ``Geometric adaptive control with neural networks for a
  quadrotor in wind fields,'' \emph{IEEE Transactions on Control Systems
  Technology}, vol.~29, no.~4, pp. 1533--1548, 2021.

\bibitem{WuEtAl2025}
Z.~Wu, S.~Cheng, P.~Zhao, A.~Gahlawat, K.~A. Ackerman, A.~Lakshmanan, C.~Yang,
  J.~Yu, and N.~Hovakimyan, ``{L1Quad}: {L}1 adaptive augmentation of geometric
  control for agile quadrotors with performance guarantees,'' \emph{IEEE
  Transactions on Control Systems Technology}, vol.~33, no.~2, pp. 597--612,
  2025.

\bibitem{LiangEtAl2022}
W.~Liang, Z.~Chen, and B.~Yao, ``Geometric adaptive robust hierarchical control
  for quadrotors with aerodynamic damping and complete inertia compensation,''
  \emph{IEEE Transactions on Industrial Electronics}, vol.~69, no.~12, pp.
  13\,213--13\,224, 2022.

\bibitem{GamagedaraLee2022}
K.~Gamagedara and T.~Lee, ``Geometric adaptive controls of a quadrotor unmanned
  aerial vehicle with decoupled attitude dynamics,'' \emph{Journal of Dynamic
  Systems, Measurement, and Control}, vol. 144, no.~3, p. 031002, 2022.

\bibitem{TROEstimat}
T.~Lee, P.~M. Wensing, and F.~C. Park, ``Geometric robot dynamic
  identification: A convex programming approach,'' \emph{IEEE Transactions on
  Robotics}, vol.~36, no.~2, pp. 348--365, 2020.

\bibitem{LeePark2018}
T.~Lee and F.~C. Park, ``A geometric algorithm for robust multibody inertial
  parameter identification,'' \emph{IEEE Robotics and Automation Letters},
  vol.~3, no.~3, pp. 2455--2462, 2018.

\bibitem{LeeKwonPark2018}
T.~Lee, J.~Kwon, and F.~C. Park, ``A natural adaptive control law for robot
  manipulators,'' in \emph{2018 IEEE/RSJ International Conference on
  Intelligent Robots and Systems}, 2018, pp. 8628--8635.

\bibitem{AnonioTCST}
G.~Antonelli, E.~Cataldi, F.~Arrichiello, P.~Robuffo~Giordano, S.~Chiaverini,
  and A.~Franchi, ``Adaptive trajectory tracking for quadrotor mavs in presence
  of parameter uncertainties and external disturbances,'' \emph{IEEE
  Transactions on Control Systems Technology}, vol.~26, no.~1, pp. 248--254,
  2018.

\bibitem{FalconiEtAl2018}
G.~P. Falcon{\'i}, J.~Angelov, and F.~Holzapfel, ``Adaptive fault-tolerant
  position control of a hexacopter subject to an unknown motor failure,''
  \emph{International Journal of Applied Mathematics and Computer Science},
  vol.~28, no.~2, pp. 309--321, 2018.

\bibitem{HafnerEtAl2023}
S.~Hafner, B.~Hosseini, and F.~Holzapfel, ``Least squares based adaptive
  control allocation,'' in \emph{2023 IEEE Conference on Control Technology and
  Applications}, 2023, pp. 651--656.

\bibitem{LiEtAl2023}
H.~Li, S.~Myschik, and F.~Holzapfel, ``Null-space-excitation-based adaptive
  control for an overactuated hexacopter model,'' \emph{Journal of Guidance,
  Control, and Dynamics}, vol.~46, no.~3, pp. 483--498, 2023.

\bibitem{HafnerEtAl2024}
S.~Hafner, A.~D. Ryals, H.~Li, L.~Pollini, and F.~Holzapfel, ``Kalman filter
  based adaptive control allocation,'' in \emph{2024 32nd Mediterranean
  Conference on Control and Automation}, 2024, pp. 113--118.

\bibitem{FranceschiniEtAl2026}
G.~Franceschini, G.~Raos, G.~Gozzini, and D.~Invernizzi, ``Adaptive control
  allocation for incremental nonlinear dynamic inversion under actuator
  degradation,'' in \emph{2026 34th Mediterranean Conference on Control and
  Automation}, 2026, pp. 704--709.

\bibitem{adaptiveTri}
D.~K. Nguyen, V.~V. Putov, and V.~N. Sheludko, ``Adaptive robust control of a
  tricopter with rotary propellers under uncertainty and limited input
  actions,'' in \emph{2023 V International Conference on Control in Technical
  Systems (CTS)}, 2023, pp. 13--16.

\bibitem{DucardHua2023}
G.~Ducard and M.-D. Hua, ``{WCA}: A new efficient nonlinear adaptive control
  allocation for planar hexacopters,'' \emph{IEEE Access}, vol.~11, pp.
  37\,714--37\,748, 2023.

\bibitem{YangEtAl2025}
J.~Yang, X.~Xia, X.~He, and Y.~Wang, ``Adaptive control allocation for a new
  bi-copter with center of gravity uncertainty,'' \emph{IEEE Robotics and
  Automation Letters}, vol.~10, no.~6, pp. 6167--6174, 2025.

\bibitem{FloresEtAl2026}
A.~Flores, A.~M. de~Oca, J.-B. Mouret, T.~Raharijaona, F.~Ruffier, and
  G.~Flores, ``Robust adaptive control for fully actuated hexa-rotors without
  precise knowledge of rotor poses,'' \emph{International Journal of Robust and
  Nonlinear Control}, vol.~36, no.~9, pp. 4913--4933, 2026.

\bibitem{jiahao2021knowledge}
T.~Z. Jiahao, M.~A. Hsieh, and E.~Forgoston, ``Knowledge-based learning of
  nonlinear dynamics and chaos,'' \emph{Chaos: An Interdisciplinary Journal of
  Nonlinear Science}, vol.~31, no.~11, 2021.

\bibitem{alharbat2025external}
A.~Alharbat, G.~Ruscelli, R.~Diversi, and A.~Mersha, ``External-wrench
  estimation for aerial robots exploiting a learned model,'' in \emph{2025
  International Conference on Unmanned Aircraft Systems (ICUAS)}.\hskip 1em
  plus 0.5em minus 0.4em\relax IEEE, May 2025, pp. 323--331.

\bibitem{shi2019neural}
G.~Shi, X.~Shi, M.~O’Connell, R.~Yu, K.~Azizzadenesheli, A.~Anandkumar,
  Y.~Yue, and S.-J. Chung, ``Neural lander: Stable drone landing control using
  learned dynamics,'' in \emph{2019 international conference on robotics and
  automation (icra)}.\hskip 1em plus 0.5em minus 0.4em\relax IEEE, 2019, pp.
  9784--9790.

\bibitem{bauersfeld2021neurobem}
L.~Bauersfeld, E.~Kaufmann, P.~Foehn, S.~Sun, and D.~Scaramuzza, ``Neurobem:
  Hybrid aerodynamic quadrotor model,'' \emph{RSS: Robotics, Science, and
  Systems}, 2021.

\bibitem{torrente2021data}
G.~Torrente, E.~Kaufmann, P.~F{\"o}hn, and D.~Scaramuzza, ``Data-driven mpc for
  quadrotors,'' \emph{IEEE Robotics and Automation Letters}, vol.~6, no.~2, pp.
  3769--3776, 2021.

\bibitem{saviolo2023learning}
A.~Saviolo and G.~Loianno, ``Learning quadrotor dynamics for precise, safe, and
  agile flight control,'' \emph{Annual Reviews in Control}, vol.~55, pp.
  45--60, 2023.

\bibitem{MIQP}
A.~Ali, F.~Romano, C.~Gabellieri, P.~van Goor, F.~Ruggiero, and A.~Franchi,
  ``Mind the gap: Online control allocation for multirotors with low-speed
  deadbands,'' in \emph{2026 International Conference on Unmanned Aircraft
  Systems (ICUAS)}, 2026, pp. 57--64.

\bibitem{BulloLewis2004}
F.~Bullo and A.~D. Lewis, \emph{Geometric Control of Mechanical Systems}.\hskip
  1em plus 0.5em minus 0.4em\relax New York: Springer, 2004.

\bibitem{LeeRiemannian2018}
J.~M. Lee, \emph{Introduction to Riemannian Manifolds}, 2nd~ed.\hskip 1em plus
  0.5em minus 0.4em\relax Cham: Springer, 2018.

\bibitem{BoydVandenberghe2004}
S.~Boyd and L.~Vandenberghe, \emph{Convex Optimization}.\hskip 1em plus 0.5em
  minus 0.4em\relax Cambridge: Cambridge University Press, 2004.

\bibitem{Khalil2002}
H.~K. Khalil, \emph{Nonlinear Systems}, 3rd~ed.\hskip 1em plus 0.5em minus
  0.4em\relax Upper Saddle River, NJ: Prentice Hall, 2002.

\bibitem{LeeSmooth2013}
J.~M. Lee, \emph{Introduction to Smooth Manifolds}, 2nd~ed.\hskip 1em plus
  0.5em minus 0.4em\relax New York: Springer, 2013.

\end{thebibliography}
\section{Proofs}
\subsection{Proof of Proposition~\ref{prop:tracking_control}}
\label{proptracking}
Substituting the allocator~\eqref{eq:geometric_control_law} into the plant~\eqref{eq:plant_dynamics}, and using the full-row-rank condition, gives the reference wrench minus the stated allocation residual. Expanding using the adjoint differentiation identity and the differential of the Lie-group logarithm give the desired-twist and pose-error dynamics; these standard identities are reviewed in~\cite{BulloLewis2004}.
\subsection{Proof of Lemma~\ref{lem:parameter-manifold-metric}}
\label{lemmaMetric}
The bilinear form~\eqref{eq:parameter_product_metric} is the direct sum of the weighted Sasaki metric~\eqref{sask} and the positive scalar metrics~\eqref{metricPositiv}, over the rotor factors. Smoothness and positive definiteness follow from the positive gains and coefficients. This is the standard product-metric construction~\cite{LeeRiemannian2018}.
\subsection{Proof of Lemma~\ref{lem:projection_preserves_surjectivity}}
\label{lemmaProj}
For Item~1, notice that the tangent constraint set $\mathcal K_B(\Theta)$ forms a nonempty closed half-space in the inner-product space specified by the metric. The strictly convex squared-distance objective is therefore satisfied by the unique half-space projection~\eqref{eq:generic_projected_vector} whose formula follows from standard Lagrangian multiplier calculations~\cite{BoydVandenberghe2004}. The solution is also global due to the convexity of the objective and $\mathcal K_B(\Theta)$. In the active case, the metric normal to the half-space boundary of $\mathcal K_B(\Theta)$, i.e. $q_B$, is nonzero, \textcolor{black}{which makes} the denominator of~\eqref{eq:generic_projected_vector} always positive.

For Item~2, observe that the spectral barrier can be rewritten as
\(
B(A)=-\sum_{i=1}^{m}\log\left[
 (\sigma_i^2(A)-\sigma_-^2)(\sigma_+^2-\sigma_i^2(A))\right].
\)
This $\sigma_+$ bounds the matrices in the sublevel set $\mathcal S_A$ as $||A||_F<\sqrt{m} \sigma_+$ whereas the barrier diverges as any $\sigma_i$ approaches either spectral boundary. Along the projected update, let the barrier slack be 
\(
h_B(\Theta):=B_{\max}-\phi(\Theta).
\) Hence from the tangent constraint set, we have
\(
\dot h_B=-\mathrm d\phi_\Theta[X^p]\geq-\kappa_Bh_B.
\)
The Comparison Lemma~\cite{Khalil2002} therefore shows that
\(
h_B(\Theta(t))\geq e^{-\kappa_B(t-t_0)}h_B(\Theta(t_0))\geq0,
\)
as long as $h_B(\Theta(t_0))\geq0$, proving that the set $\mathcal S_\Theta$, and, by definition, $\mathcal S_A$ \textcolor{black}{are} forward invariant.
\subsection{Proof of Proposition~\ref{AdaptiveProp}}
\label{PropAdapt}
First notice that the adaptive law is gradient-based, which is computed as follows. Consider a tangent variation
\(\delta\widehat\theta_j=(\xi_j,\zeta_j,\delta c_{f,j},\delta c_{\tau,j})\), where
\(\delta\widehat m_j=\xi_j\) and
\(\delta\widehat\beta_j=\zeta_j-(\widehat\beta_j^\top\xi_j)\widehat m_j\),
with \(\xi_j,\zeta_j\in T_{\widehat m_j}S^2\).
Differentiating the allocation column, pairing with \(z\), and summing over all columns \textcolor{black}{gives}
\begin{equation} \resizebox{1\columnwidth}{!}{$\displaystyle
\begin{aligned}
z^\top
D&\mathcal A_{\widehat\Theta}
[\delta\widehat\Theta]u
=
\sum_{j=1}^n u_j\Bigl\{
\xi_j^\top
\left[
\widehat c_{f,j}z_f
-k_j\widehat c_{\tau,j}z_\tau
-\widehat c_{f,j}
 (\widehat m_j^\top z_\tau)\widehat\beta_j
\right]
\\
&+\widehat c_{f,j}\zeta_j^\top z_\tau
+\left(
\widehat m_j^\top z_f
+\widehat\beta_j^\top z_\tau
\right)\delta c_{f,j}
-k_j
(\widehat m_j^\top z_\tau)
\delta c_{\tau,j}
\Bigr\}.
\end{aligned}
$} \label{directFull}\end{equation}
Since, from the definition of the metric adjoint \eqref{eq:metric_adjoint_definition}, one gets
\begin{equation}
g_{\widehat\Theta}
\left(
\mathcal G(\widehat\Theta,u)^*z,
\delta\widehat\Theta
\right)
=
z^\top
D\mathcal A_{\widehat\Theta}
[\delta\widehat\Theta]u, \label{equagrad}
\end{equation}
matching the coefficients of the four tangent components in~\eqref{directFull} with the product metric~\eqref{eq:parameter_product_metric} yields the update $\mathcal G(\widehat\Theta,u)^*z$~\eqref{adaptivelawComplete}. The tangent components use \(\widehat P_j\) because \(\xi_j,\zeta_j\) are orthogonal to \(\widehat m_j\). The ambient expression for \(\dot{\widehat\beta}_j\) follows by differentiating \(\widehat m_j^\top\widehat\beta_j=0\). This derivation requires only \(z\in\mathbb R^6\); the projected case uses the same calculation with the barrier gradient \(q_B\).

For Item~1, substitution gives
\(\widehat m_j^\top\dot{\widehat m}_j=0\) and
\(\frac{d}{dt}(\widehat m_j^\top\widehat\beta_j)=0\).
Thus the unit-length and tangency constraints are preserved. Each positive coefficient obeys a scalar multiplicative differential equation; its solution is its positive initial value times the exponential of an integral, so positivity holds throughout the solution interval. For Item~2, the metric-adjoint identity and \(\dot{\widehat\Theta}=-\mathcal G^*z\) give
\(
z^\top D\mathcal A_{\widehat\Theta}[\dot{\widehat\Theta}]u
=-g_{\widehat\Theta}(\mathcal G^*z,\mathcal G^*z)\leq0.
\)
Positivity of $g_{\widehat\Theta}$ makes the inequality strict exactly when \(\dot{\widehat\Theta}\neq0\).

\subsection{Proof of Proposition~\ref{prop:transverse_coordinate_representation}}
\label{PropTube}
The full rank of \(D_{\widehat\Theta}h\) makes the map \(\widehat\Theta\mapsto h(t_0,\widehat\Theta,\Theta_0)\) a submersion. The submersion theorem supplies complementary coordinates \(\psi\) such that
\begin{equation}
\begin{bmatrix}
D_{\widehat\Theta}h(t_0,\widehat\Theta_0,\Theta_0)
\\
D\psi_{\widehat\Theta_0}
\end{bmatrix}
:
T_{\widehat\Theta_0}\mathcal M_\Theta
\longrightarrow
\mathbb R^{d_\Theta}
\label{eq:combined_coordinate_differential}
\end{equation}
is an isomorphism. It remains so locally by continuity. Since the remaining components of \(\Phi\) are identity coordinates, its differential is also an isomorphism. The inverse-function theorem thus implies that \(\Phi\)
is a local diffeomorphism, with inverse parameter map
\(\widehat\Theta=\varphi(t,\eta,\nu,\Theta)\); see~\cite{LeeSmooth2013} for these standard coordinate results.

Applying the chain rule to \(\eta=h(t,\widehat\Theta,\Theta)\) and \(\nu=\psi(\widehat\Theta)\), inserting the update, and substituting the local inverse gives~\eqref{eq:transformed_adaptive_closed_loop}. At \(x=0\), \(W_r(t,0)=W_r^\star(t)\), hence \(\overline\rho(t,0,\eta,\nu,\Theta)=\eta\).

For Item~3, the stated forward-invariance conditions keep \(\zeta(t)\in\mathcal K_\zeta\). The induced-norm bounds give
\(\|d(t,\zeta)\|\leq d_0\ell_w+\overline K_\Theta\ell=\overline d_{\ell,\ell_w}\).
Consequently
\begin{align}
\dot  V_\perp(t,\xi(t),\zeta(t))
&\leq
-\alpha  V_\perp
+\beta\|d\|^2
\leq
-\alpha  V_\perp
+\beta\overline d_{\ell,\ell_w}^{\,2}
\nonumber\\
&\leq
-\alpha
\left(
 V_\perp-R_{\ell,\ell_w}
\right).
\label{eq:tube_comparison_inequality}
\end{align}
The Comparison Lemma~\cite{Khalil2002} yields
\begin{equation}
 V_\perp(t)-R_{\ell,\ell_w}
\leq
e^{-\alpha(t-t_0)}
\left(
V_\perp(t_0)-R_{\ell,\ell_w}
\right),
\label{eq:tube_comparison_solution}
\end{equation}
thus \(V_\perp(t_0)\leq R_{\ell,\ell_w}<\overline V\) implies \(V_\perp(t)\leq R_{\ell,\ell_w}\), proving forward invariance. Combining this bound with \(c_1\|\xi\|^2\leq\mathcal V_\perp\) gives~\eqref{eq:forward_invariant_tube_radius}.

\subsection{Proof of Theorem~\ref{thm:robust_tube_stability}}
\label{StabilityTheorem}
Consider the Lyapunov function \(\mathcal V_\perp:
T\times\mathcal U_\xi\times\mathcal K_\zeta
\to\mathbb R_{\geq0}\)
\begin{equation}
\begin{aligned}
\mathcal V_\perp(\xi)
={}&
\frac12\|e\|^2
+\frac12s^\top\mathbb I s
+\frac{\alpha}{2}e_\Pi^\top P_\Pi e_\Pi
+e^\top H\mathbb I s
\\
&+
\frac12\eta^\top P_\eta\eta
+x^\top P_{x,\eta}\eta
=
\frac12\xi^\top\mathcal P_{x,\eta}\xi,
\end{aligned}
\label{eq:complete_transverse_Lyapunov}
\end{equation}
where
\begin{equation}
\mathcal P_{x,\eta}
=
\begin{bmatrix}
\mathcal P_x & P_{x,\eta}\\
P_{x,\eta}^\top & P_\eta
\end{bmatrix},
\quad
\mathcal P_x
=
\begin{bmatrix}
I_6 & H\mathbb I & 0\\
\mathbb I H^\top & \mathbb I & 0\\
0 & 0 & \alpha P_\Pi
\end{bmatrix},
\label{eq:complete_Lyapunov_matrix}
\end{equation}
with $\mathcal V_x:=\tfrac12x^\top\mathcal P_x x$ denoting the tracking storage. Positive-definiteness of this candidate $\mathcal V_\perp(\xi)$ requires
\(\mathcal P_{x,\eta}\succ0\), which is guaranteed under the gain
conditions
\[
I_6-H\mathbb I H^\top\succ0,
\qquad
P_\eta
-
P_{x,\eta}^\top
\mathcal P_x^{-1}
P_{x,\eta}
\succ0,
\]
together with
\(\mathbb I,P_\Pi,P_\eta\succ0\) and \(\alpha>0\). Thus
\(
c_1\|\xi\|^2
\leq
\mathcal V_\perp(\xi)
\leq
c_2\|\xi\|^2,
\)
where
\(
c_1
=
\frac12\lambda_{\min}(\mathcal P_{x,\eta}),
\;
c_2
=
\frac12\lambda_{\max}(\mathcal P_{x,\eta}).
\)
These constants are independent of \(t_0\) and uniform over
\(\zeta\in\mathcal K_\zeta\), ensuring that every admissible evolution of $\nu \in \mathcal K_\nu$ preserves the validity of the candidate.

Next, we differentiate~\eqref{eq:complete_transverse_Lyapunov} along~\eqref{eq:exact_transverse_tube_dynamics}. Using the metric-compatibility identity \(s^\top\mathbb I\nabla_{(s+V_d^b-K_e e)}s=0\),
it yields the complete derivative to be
\begin{align}
\dot{\mathcal V}_\perp
={}&
\mathcal T
+
\left(
-H^\top e-s+\alpha P_\Pi e_\Pi
\right)^\top r_\rho
\nonumber\\
&+
\eta^\top
\left(
-H^\top e-s+\alpha P_\Pi e_\Pi
\right)
+\eta^\top P_{x,\eta}^\top f_x
\nonumber\\
&+
\eta^\top P_{x,\eta}^\top B_\rho\eta
+\eta^\top P_{x,\eta}^\top B_\rho r_\rho
\nonumber\\
&+
\left(
P_\eta\eta+P_{x,\eta}^\top x
\right)^\top
(d+\delta_\eta)
-
z^\top K_N^\top
\left(
P_\eta\eta+P_{x,\eta}^\top x
\right),
\label{eq:tube_exact_derivative}
\end{align}
where $\mathcal T(t,x,\zeta)$ collects this tracking contribution
\begin{equation}
\begin{aligned}
\mathcal T(t,x,&\zeta)
={}
-e^\top\mathcal J K_e e
+e^\top\mathcal J s
-s^\top K_s s
-\frac{\alpha}{2}e_\Pi^\top Q_\Pi e_\Pi
\\
&+
(s-K_e e)^\top
\mathcal J^\top H\mathbb I s
-
e^\top H\mathbb I
\nabla_{(s+V_d^b-K_e e)}s
-e^\top HK_s s.
\end{aligned}
\label{eq:tube_tracking_part}
\end{equation}
Now, the term $-
z^\top K_N^\top
\left(
P_\eta\eta+P_{x,\eta}^\top x
\right)$ can be further factorized as
\begin{align}
&-
z^\top K_N^\top
\left(
P_\eta\eta+P_{x,\eta}^\top x
\right)
\\
&\quad=
\underbrace{
-z^\top\mathcal G\mathcal G^*
P_{x,\eta}^\top x
}_{\text{known}}
+
z^\top
\Bigg(
\mathcal G\mathcal G^*
\left[
E_A^\top
\left(
P_\eta\eta+P_{x,\eta}^\top x
\right)
-P_\eta\eta
\right]
\\&+ 
\mathcal G D\mathcal A_{\widehat\Theta}^{*}
\left[
c
\left(
A_\perp^\top
\left(
P_\eta\eta+P_{x,\eta}^\top x
\right)
\right)^\top
\right]
\Bigg)
\end{align}
where \(
c
:=
\left(
\widehat A\widehat A^\top
\right)^{-1}W_r
\in\mathbb R^6,
\;
A_\perp
:=
A\left(
I_n-\widehat A^\dagger\widehat A
\right)
\in\mathbb R^{6\times n}
\). Hence, since $\mathcal G$ is surjective, setting
\(
z
=
\left(
\mathcal G\mathcal G^*
\right)^{-1}
K_zP_{x,\eta}^\top x,
\;
K_z=K_z^\top\succ0,
\)
renders the known term
\[
\begin{aligned}
-z^\top\mathcal G\mathcal G^*
P_{x,\eta}^\top &x
=
-x^\top P_{x,\eta}
K_z^\top
\left(
\mathcal G\mathcal G^*
\right)^{-\top}
\mathcal G\mathcal G^*
P_{x,\eta}^\top x
\\
&=
-x^\top P_{x,\eta}
K_zP_{x,\eta}^\top x
\leq
-\lambda_{\min}(K_z)
\left\|
P_{x,\eta}^\top x
\right\|^2
\end{aligned}
\]
 negative definite in the known signal \(P_{x,\eta}^\top x\). Alternatively, since \(\mathcal G\mathcal G^*\succ0\) locally, setting
\(
z=C_z x=-\frac{1}{\varepsilon}
P_{x,\eta}^\top x
\)
where $C_z
=
\begin{bmatrix}
-H^\top & -I_6 & \alpha P_\Pi
\end{bmatrix}$, leads to the bound
\[
\begin{aligned}
-z^\top\mathcal G\mathcal G^*
&P_{x,\eta}^\top x
=
\varepsilon x^\top C_z^\top
\mathcal G\mathcal G^*C_zx
\\
&=
\varepsilon
\left\|
(\mathcal G\mathcal G^*)^{1/2}C_zx
\right\|^2
\leq
\varepsilon
\lambda_{\max}(\mathcal G\mathcal G^*)
\|C_zx\|^2.
\end{aligned}
\]

We next bound the terms in
\eqref{eq:tube_exact_derivative} on
\(\mathcal U_\xi\times\mathcal K_\zeta\). First, let
\[
\|\mathcal J-I_6\|\leq\delta_J,
\;
\|\mathcal J\|\leq\overline J,
\;
\|\mathbb I\nabla_{(s+V_d^b-K_e e)} s\|
\leq
\ell_\nabla\|s\|,
\]
be satisfied in that neighborhood, and define these constant scalars from the tracking error and filter gains $H$, $K_s$, $\alpha$, $Q_\Pi$ and $K_e$
\begin{align}
a_e
&:=
\lambda_{\min}(K_e)-\delta_J\|K_e\|,\;
a_s
:=
\lambda_{\min}(K_s)
-\overline J\|H\mathbb I\|,
\nonumber\\
a_\Pi
&:=
\frac{\alpha}{2}\lambda_{\min}(Q_\Pi),
\nonumber\\
b_{es}
&:=
\overline J
+\overline J\|K_e\|\|H\mathbb I\|
+\|H\|\ell_\nabla
+\|HK_s\|.
\label{eq:tube_tracking_constants}
\end{align}
Hence bounding the tracking term \eqref{eq:tube_tracking_part} can be achieved by expressing it as
\[
\begin{aligned}
\mathcal T(t,x,\zeta)
\leq{}&
-a_e\|e\|^2
-a_s\|s\|^2
-a_\Pi\|e_\Pi\|^2
+b_{es}\|e\|\|s\|,
\end{aligned}
\]
or more compactly as
\begin{equation}
\mathcal T(t,x,\zeta)
\leq
-\lambda_{\min}(\mathcal Q_x)\|x\|^2.
\label{eq:tube_tracking_bound}
\end{equation}
where \begin{equation}
\mathcal Q_x
:=
\begin{bmatrix}
a_e&-\dfrac{b_{es}}{2}&0\\
-\dfrac{b_{es}}{2}&a_s&0\\
0&0&a_\Pi
\end{bmatrix}\succ0.
\label{eq:tube_Qx}
\end{equation}

Now, the parameter-related terms in \eqref{eq:tube_exact_derivative} can be bounded as follows. Substituting $z=C_z x=-\frac{1}{\varepsilon}
P_{x,\eta}^\top x$ gives 
\begin{align}
\dot{\mathcal V}_\perp
={}&
\mathcal T
+x^\top C_z^\top r_\rho
+\eta^\top(I_6-P_\eta K_N)C_zx
\nonumber\\
&-
\varepsilon\eta^\top C_zf_x
-\varepsilon\eta^\top
(\mathbb I^{-1}+\alpha P_\Pi)\eta
\nonumber\\
&-
\varepsilon\eta^\top
(\mathbb I^{-1}+\alpha P_\Pi)r_\rho
+\varepsilon x^\top C_z^\top K_NC_zx
\nonumber\\
&+
(P_\eta\eta-\varepsilon C_zx)^\top
(d+\delta_\eta).
\label{eq:tube_exact_derivative2}
\end{align}
 Notice that because the closed-loop maps in \eqref{eq:exact_transverse_tube_dynamics} are continuously differentiable and
\(\mathcal K_\zeta\) is compact (Proposition \ref{prop:transverse_coordinate_representation}), the vanishing conditions
\(
r_\rho(t,0,\eta,\zeta)=0,
\;
\delta_\eta(t,0,\zeta)=0
\)
give uniform constants satisfying
\begin{equation}
\begin{aligned}
\|r_\rho(t,x,\eta,\zeta)\|
&\leq
\ell_\rho\|x\|,
\\
\|\delta_\eta(t,\eta,\zeta)\|
&\leq
\ell_\eta\|\eta\|,
\\
\|C_zf_x(t,x,\zeta)\|
&\leq
\ell_f\|x\|.
\end{aligned}
\label{eq:tube_nonlinear_bounds}
\end{equation}
Furthermore, let the 
\(
c_z:=\|C_z\|,\;
\|I_6-P_\eta K_N\|\leq\delta_N,\;
\lambda_{\max}\!\left(\operatorname{sym}(K_N)\right)
\leq\overline k_N,\;
\underline{d}_z:=\lambda_{\min}(\mathbb I^{-1}+\alpha P_\Pi)>0,
\) $\overline{p}_\eta:=\lambda_{\max}(P_\eta)$, $b_d=\sqrt{\lambda_{\text{max}}(\varepsilon^2 C_zC_z^\top +P^2_\eta)}$ and $\overline{d}_z:=\lambda_{\max}(\mathbb I^{-1}+\alpha P_\Pi)>0$. The individual terms in \eqref{eq:tube_exact_derivative2} thus are bounded as
\begin{align*}
x^\top C_z^\top r_\rho
&\leq
c_z\ell_\rho\|x\|^2,
\\
\eta^\top(I_6-P_\eta K_N)C_z x
&\leq
\delta_Nc_z\|x\|\|\eta\|,
\\
-\varepsilon\eta^\top C_zf_x
&\leq
\varepsilon\ell_f\|x\|\|\eta\|,
\\
-\varepsilon\eta^\top (\mathbb I^{-1}+\alpha P_\Pi)\eta
&\leq
-\varepsilon \underline{d}_z\|\eta\|^2,
\\
-\varepsilon\eta^\top (\mathbb I^{-1}+\alpha P_\Pi)r_\rho
&\leq
\varepsilon \overline{d}_z\ell_\rho
\|x\|\|\eta\|,
\\
\varepsilon x^\top C_z^\top K_NC_z x
&\leq
\varepsilon\overline k_Nc_z^2\|x\|^2,
\\
(P_\eta\eta-\varepsilon C_z x)^\top\delta_\eta
&\leq
\overline{p}_\eta\ell_\eta\|\eta\|^2
+
\varepsilon c_z\ell_\eta\|x\|\|\eta\|,
\\ 
(P_\eta\eta-\varepsilon C_z x)^\top d(t,\zeta) &\leq b_d\|\xi\|\overline{d}_{\ell,\ell_w}.
\end{align*}
Substituting these bounds and the tracking bound in \eqref{eq:tube_tracking_bound} in $\dot{\mathcal V}_\perp$ expression \eqref{eq:tube_exact_derivative2} yields 
\begin{align}
\dot{\mathcal V}_\perp
\leq{}
-A_\varepsilon\|x\|^2
-B_\varepsilon\|\eta\|^2
+C_\varepsilon\|x\|\|\eta\|
+b_d\|\xi\|\overline{d}_{\ell,\ell_w},
\label{eq:tube_derivative_first_bound}
\end{align}
where
\begin{align}
A_\varepsilon
&:=
\lambda_{\min}(\mathcal Q_x)-c_z\ell_\rho
-\varepsilon\overline k_Nc_z^2,
\nonumber\\
B_\varepsilon
&:=
\varepsilon \underline{d}_z-\overline{p}_\eta\ell_\eta,
\nonumber\,
C_\varepsilon:=
\delta_Nc_z
+\varepsilon
\left(
\ell_f+\overline{d}_z\ell_\rho+c_z\ell_\eta
\right).
\label{eq:tube_ABC}
\end{align}
Choose the design parameters and the neighborhood so that
\begin{equation}
A_\varepsilon>0,
\quad
B_\varepsilon-\frac{C_\varepsilon^2}{4A_\varepsilon}>0,
\label{eq:tube_dominance}
\end{equation} which renders \[
\mathcal Q_\varepsilon
:=
\begin{bmatrix}
A_\varepsilon&-\dfrac{C_\varepsilon}{2}\\
-\dfrac{C_\varepsilon}{2}&B_\varepsilon
\end{bmatrix}
\succ0,
\]
hence the derivative $\dot{\mathcal V}_\perp$ \textcolor{black}{satisfies} the form
\[
\dot{\mathcal V}_\perp
\leq
-\lambda_{\min}(\mathcal Q_\varepsilon)\|\xi\|^2
+b_d\|\xi\|\overline{d}_{\ell,\ell_w}.
\]
Applying Young's inequality gives
\[
b_d\|\xi\|\overline{d}_{\ell,\ell_w}
\leq
\frac{\lambda_{\min}(\mathcal Q_\varepsilon)}{2}\|\xi\|^2
+
\frac{b_d^2}{2\lambda_{\min}(\mathcal Q_\varepsilon)}\overline{d}_{\ell,\ell_w}^2,
\]
and hence
\begin{equation}
\dot{\mathcal V}_\perp
\leq
-\frac{\lambda_{\min}(\mathcal Q_\varepsilon)}{2}\|\xi\|^2
+
\frac{b_d^2}{2\lambda_{\min}(\mathcal Q_\varepsilon)}
\overline{d}_{\ell,\ell_w}^2,
\label{eq:tube_derivative_ISS}
\end{equation}
or, \textcolor{black}{equivalently}
\begin{equation}
\dot{\mathcal V}_\perp
\leq
-\frac{\lambda_{\min}(\mathcal Q_\varepsilon)}{2}
\left(\mathcal V_\perp-R_{\ell,\ell_w}\right).
\label{eq:tube_boundary_inequality}
\end{equation}
which is exactly the form in \eqref{eq:tube_comparison_inequality}. This proves that the forward-invariant tube $\mathcal T_{\ell,\ell_w}(t)$ shown in Proposition \ref{prop:transverse_coordinate_representation} exists and is additionally attractive. Since
\(\mathcal K_\zeta\) is forward invariant, the complete solution remains
in \(\mathcal U_\xi\times\mathcal K_\zeta\). 

Finally, it remains to establish exponential convergence in distance to the
tube. Introduce the norm induced by \(\mathcal P_\varepsilon\)
\[
\|\xi\|_{\mathcal P_\varepsilon}
:=
\sqrt{\xi^\top\mathcal P_\varepsilon\xi}
=
\sqrt{2\mathcal V_\perp(\xi)}.
\]
For \(\zeta\in\mathcal K_\zeta\), the corresponding distance to the tube
in the transverse coordinates is
\[
\operatorname{dist}_{\mathcal P_\varepsilon}
\left(
(\xi,\zeta),\mathcal T_{\ell,\ell_w}(t)
\right)
=
\left[
\|\xi\|_{\mathcal P_\varepsilon}
-\sqrt{2R_{\ell,\ell_w}}
\right]_+.
\]
where $[a]_+ := \max\{a,0\}$. Outside the tube, \eqref{eq:tube_boundary_inequality} yields
\begin{align*}
\frac{d}{dt}\operatorname{dist}_{\mathcal P_\varepsilon}
&\left(
(\xi,\zeta),\mathcal T_{\ell,\ell_w}(t)
\right)=\frac{d}{dt}\|\xi\|_{\mathcal P_\varepsilon}
=
\frac{\dot{\mathcal V}_\perp}
{\|\xi\|_{\mathcal P_\varepsilon}}
\\&\leq
-\frac{\lambda_{\min}(\mathcal Q_\varepsilon)}{4}
\frac{
\|\xi\|_{\mathcal P_\varepsilon}^2
-2R_{\ell,\ell_w}
}{
\|\xi\|_{\mathcal P_\varepsilon}
}
\\
&\leq
-\frac{\lambda_{\min}(\mathcal Q_\varepsilon)}{4}
\left(
\|\xi\|_{\mathcal P_\varepsilon}
-\sqrt{2R_{\ell,\ell_w}}
\right)
\\
&\leq
-\frac{\lambda_{\min}(\mathcal Q_\varepsilon)}{4}
\operatorname{dist}_{\mathcal P_\varepsilon}
\left(
(\xi,\zeta),\mathcal T_{\ell,\ell_w}(t)
\right).
\end{align*}
Hence integrating gives the result
\begin{align}
&\operatorname{dist}_{\mathcal P_\varepsilon}
\left(
(\xi(t),\zeta(t)),
\mathcal T_{\ell,\ell_w}(t)
\right)
\nonumber\\
&\quad\leq
e^{-\frac{\lambda_{\min}(\mathcal Q_\varepsilon)}{4}(t-t_0)}
\operatorname{dist}_{\mathcal P_\varepsilon}
\left(
(\xi(t_0),\zeta(t_0)),
\mathcal T_{\ell,\ell_w}(t_0)
\right),
\label{eq:tube_weighted_distance}
\end{align}
with the local radius in the theorem chosen as any
\(r>0\) satisfying
\begin{equation}
0<r<
\frac{
\sqrt{2\overline V}
-\sqrt{2R_{\ell,\ell_w}}
}{
\sqrt{\lambda_{\max}(\mathcal P_\varepsilon)}
}.
\label{eq:tube_local_radius}
\end{equation}
This concludes the proof of local uniform exponential stability of
\(\mathcal T_{\ell,\ell_w}(t)\).

In the zero-error case \(d(t,\zeta)\equiv0\), including constant \(g_d\) and \(q_\Theta=0\), set \(\ell=\ell_w=0\) and \(R_{0,0}=0\). Integrating~\eqref{eq:tube_boundary_inequality} and using the quadratic bounds gives
\[
\|\xi(t)\|
\leq
\sqrt{\frac{c_2}{c_1}}\,
e^{-\frac{\lambda_{\min}(\mathcal Q_\varepsilon)}{4}(t-t_0)}
\|\xi(t_0)\|.
\]
This proves the local uniform exponential stability of \(\mathcal T_{0,0}\).

\end{document}